\documentclass[11pt]{article}
\usepackage[margin=1in]{geometry}
\usepackage{fontspec}
\usepackage{unicode-math}
\usepackage{newunicodechar}
\newunicodechar{Σ}{\ensuremath{\Sigma}}
\newunicodechar{α}{\ensuremath{\alpha}}
\newunicodechar{γ}{\ensuremath{\gamma}}
\newunicodechar{η}{\ensuremath{\eta}}
\newunicodechar{λ}{\ensuremath{\lambda}}
\newunicodechar{μ}{\ensuremath{\mu}}
\newunicodechar{ξ}{\ensuremath{\xi}}
\newunicodechar{π}{\ensuremath{\pi}}
\newunicodechar{σ}{\ensuremath{\sigma}}
\newunicodechar{√}{\ensuremath{\surd}}
\newunicodechar{≤}{\ensuremath{\leq}}
\newunicodechar{⊤}{\ensuremath{\top}}
\newunicodechar{←}{\ensuremath{\leftarrow}}
\newunicodechar{→}{\ensuremath{\rightarrow}}
\newunicodechar{−}{\ensuremath{-}}

\newunicodechar{µ}{\textmu}
\usepackage{graphicx}
\usepackage{longtable,booktabs,array,calc,etoolbox}
\AtBeginEnvironment{longtable}{\footnotesize}
\newcommand{\fbx}[1]{\ensuremath{#1}}
\newunicodechar{ν}{\ensuremath{\nu}}
\newunicodechar{β}{\ensuremath{\beta}}
\usepackage{caption}
\usepackage[hidelinks]{hyperref}
\usepackage{xurl}
\usepackage{microtype}
\usepackage{placeins}
\providecommand{\tightlist}{\setlength{\itemsep}{0pt}\setlength{\parskip}{0pt}}

\title{\bfseries A shape overlap rule that predicts fly wiring also lets networks learn}
\author{Haruki Fukuda\\ \small Department of Forensic Medicine, Gunma University Graduate School of Medicine, Maebashi, Japan}
\date{}
\begin{document}
\maketitle
\begin{abstract}
Neurons form synapses only where their branches meet (Peters' rule), but contact does not guarantee connection\textsuperscript{1--8}. How little of a neuron's shape suffices to predict its partners, and whether shape alone could hold what a circuit learns, is unknown. Here we show that nine numbers per neuron---the position, extent and orientation of one Gaussian---predict much of fly wiring, and that the same overlap rule wires model circuits that learn. With no fitted parameters or connectivity data, Gaussian overlap separates connected from unconnected pairs in larval and adult \emph{Drosophila} (area under the curve 0.925 and 0.932; distance alone, 0.904 and 0.889). In the adult, orientation adds information beyond distance (+0.04 among nearby pairs; +0.03 in a preregistered test in a second fly) and indicates which cell types connect at each place. Mouse visual cortex differs: shape adds little, even at finer resolution. The fly rule, one coefficient per sender times overlap, defines a recurrent network with no weight matrix in which Dale's principle follows from the rule and exact gradients come from replaying errors through the forward wiring. Such networks learn memory and image-recognition tasks. These results suggest that one geometric rule could link how a nervous system is wired to how it learns.
\end{abstract}
\section{Introduction}

Neurons can connect only where axons and dendrites come close. The idea that wiring follows from such appositions, Peters' rule\textsuperscript{1,2}, has long been used to estimate connectivity from reconstructed morphologies\textsuperscript{3--6}. Electron-microscopy reconstructions have since shown that apposition is necessary but not sufficient: in hippocampus fewer than one in five axon--spine contacts carries a synapse\textsuperscript{7}, and the rule holds best at the level of cell types rather than of individual pairs\textsuperscript{8}.

Connectomes now pair the complete morphology of every neuron with its synapses, from flies to humans\textsuperscript{9--14}, so the question can be asked pair by pair. Models that read skeleton detail predict fly wiring well\textsuperscript{15}, and membrane contact predicts worm synapses\textsuperscript{16}. Less is known about the opposite limit: how little geometry suffices, whether the answer differs between nervous systems, and whether geometry alone could also be the substrate of computation. Connectome-constrained models of computation so far take connectivity as given\textsuperscript{17,18}.

The question also runs the other way. Brains do not store a weight matrix; their wiring is built by neurons growing into place. If much of the coupling between neurons follows from their geometry, a circuit could in principle learn by changing geometry alone. Connectome analyses cannot tell whether that is enough to compute. Here we test one rule in both directions. Each neuron is a single anisotropic Gaussian, and the coupling between two neurons is a sender coefficient times the overlap of their Gaussians (Fig. 1). We ask how well this rule predicts wiring in five connectomes (Supplementary Table 1) and confirm its central prediction in a preregistered analysis of a second fly brain. We then build recurrent networks in which, apart from biases, the Gaussians and their sender coefficients are the only learnable structure, and ask whether they learn and what shapes they take.

\begin{figure}[tbp]
\centering
\includegraphics[width=\textwidth,height=0.62\textheight,keepaspectratio]{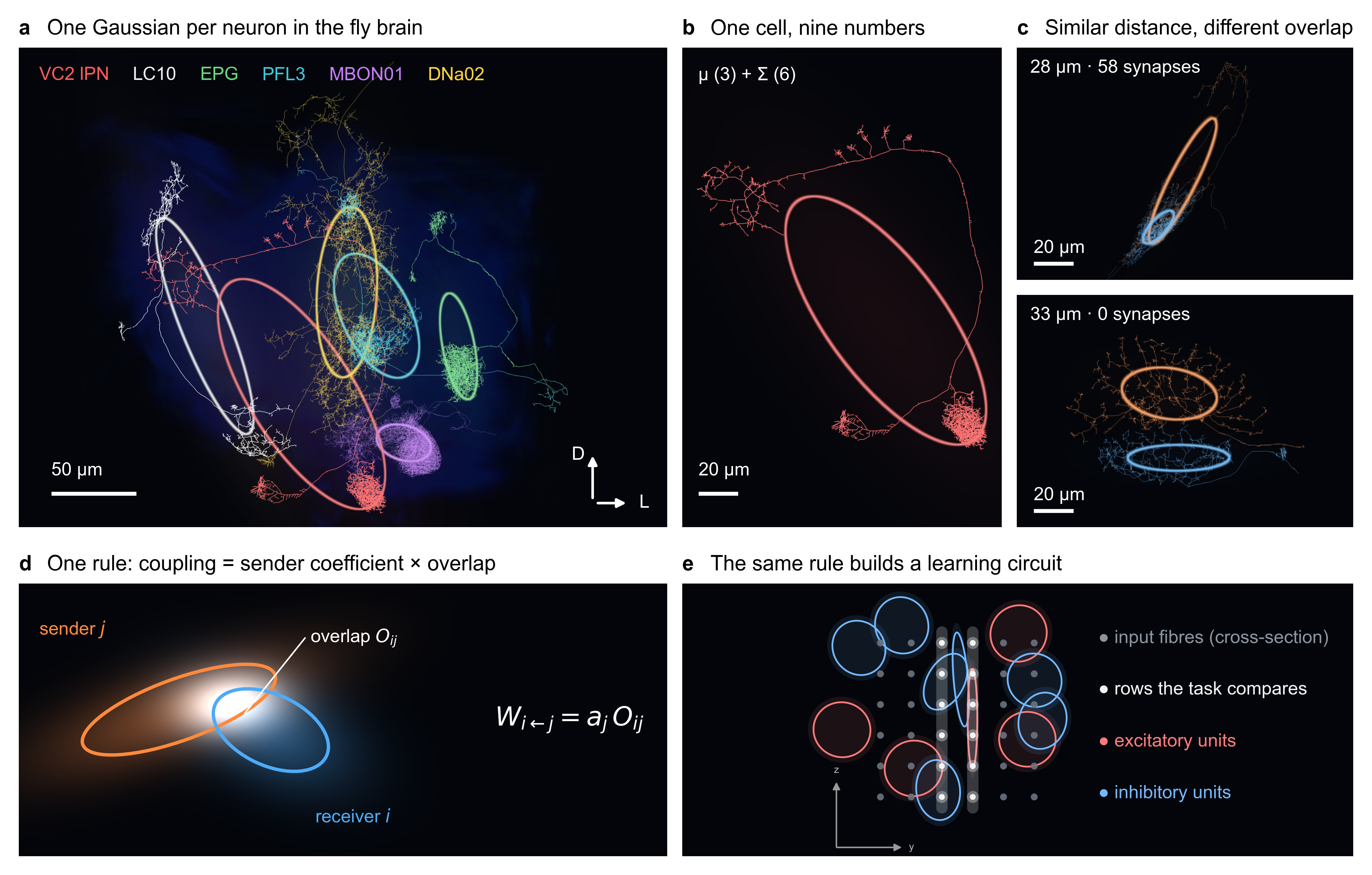}
\caption{\textbf{Figure 1. One rule, two roles.} \textbf{a}, Six hemibrain neurons of different classes (VC2 lPN, olfactory projection neuron; LC10, visual projection neuron; EPG and PFL3, central complex; MBON01, mushroom-body output; DNa02, descending neuron) within the haze of all 25,883 neuronal Gaussians. Lines, skeletons; glow, the Gaussian; rings, 1σ. Frontal view, dorsal (D) up, the fly's left (L) to the right. \textbf{b}, One neuron (VC2 lPN) and its Gaussian: position μ (three numbers) and covariance Σ (six numbers). \textbf{c}, Two pairs at similar centre distance. Top, aMe1 → aMe6b (28 µm, 58 synapses): the small Gaussian of aMe6b lies inside the elongated Gaussian of aMe1. Bottom, FB3A and ER2\_a (33 µm, 0 synapses), stacked in layers. \textbf{d}, The rule: the coupling to receiver \emph{i} from sender \emph{j} is the sender coefficient a\textsubscript{j} times the overlap O\textsubscript{ij} of the two Gaussians (bright, their product). \textbf{e}, A circuit trained on the fibre task with this rule, drawn from its learned parameters in the fibre cross-section (y--z): input fibres (dots), the two neighbouring rows of fibres that the task compares (highlighted), and interior units (rings, 0.5σ), excitatory in red and inhibitory in blue. Units between the compared rows have become thin along y. Scale bars, 50 µm (a), 20 µm (b, c).}\label{fig1}
\end{figure}

\section{Results}

\subsection{One Gaussian per neuron}

Each neuron \emph{i} is represented by the length-weighted mean μ\textsubscript{i} and covariance Σ\textsubscript{i} of its skeleton points: nine numbers for position, extent and orientation (Fig. 1a,b; Methods). The overlap of two neurons is the integral of the product of their Gaussians, O\textsubscript{ij} = N(μ\textsubscript{i} − μ\textsubscript{j}; 0, Σ\textsubscript{i} + Σ\textsubscript{j}). The overlap is symmetric, has no free parameter, and depends on distance, extent and orientation together. In a connectome, O\textsubscript{ij} scores the chance that two neurons connect. Two pairs of hemibrain neurons illustrate the idea (Fig. 1c). The Gaussians of aMe1 and aMe6b, whose centres lie 28 µm apart, overlap deeply, and the two neurons share 58 synapses. FB3A and ER2\_a, 33 µm apart, lie in stacked layers and share none. In a circuit, the coupling from unit \emph{j} to unit \emph{i} is W\textsubscript{ij} = a\textsubscript{j} O\textsubscript{ij}, with one signed coefficient a\textsubscript{j} per sender and no stored weight matrix (Fig. 1d). Because overlap is positive, the sign of this coefficient is the sign of all of a unit's outputs: every unit is excitatory or inhibitory, so Dale's principle\textsuperscript{19} follows from the form of the rule and not from an added constraint.

\subsection{Overlap alone predicts fly wiring}

Ranking ordered pairs of neurons by overlap alone, with no fitted parameter and no connectivity, separated connected from unconnected pairs with an area under the ROC curve (AUC) of 0.925 in the first-instar larva (1,019 neurons, 30,222 connected pairs) and 0.932 in the adult hemibrain (25,883 neurons, 3.7 million connected pairs; Fig. 2a). The score therefore applies unchanged to neurons with no known connections (larva 0.92, hemibrain 0.93 when all of a neuron's connections were withheld).

\begin{figure}[tbp]
\centering
\includegraphics[width=\textwidth,height=0.62\textheight,keepaspectratio]{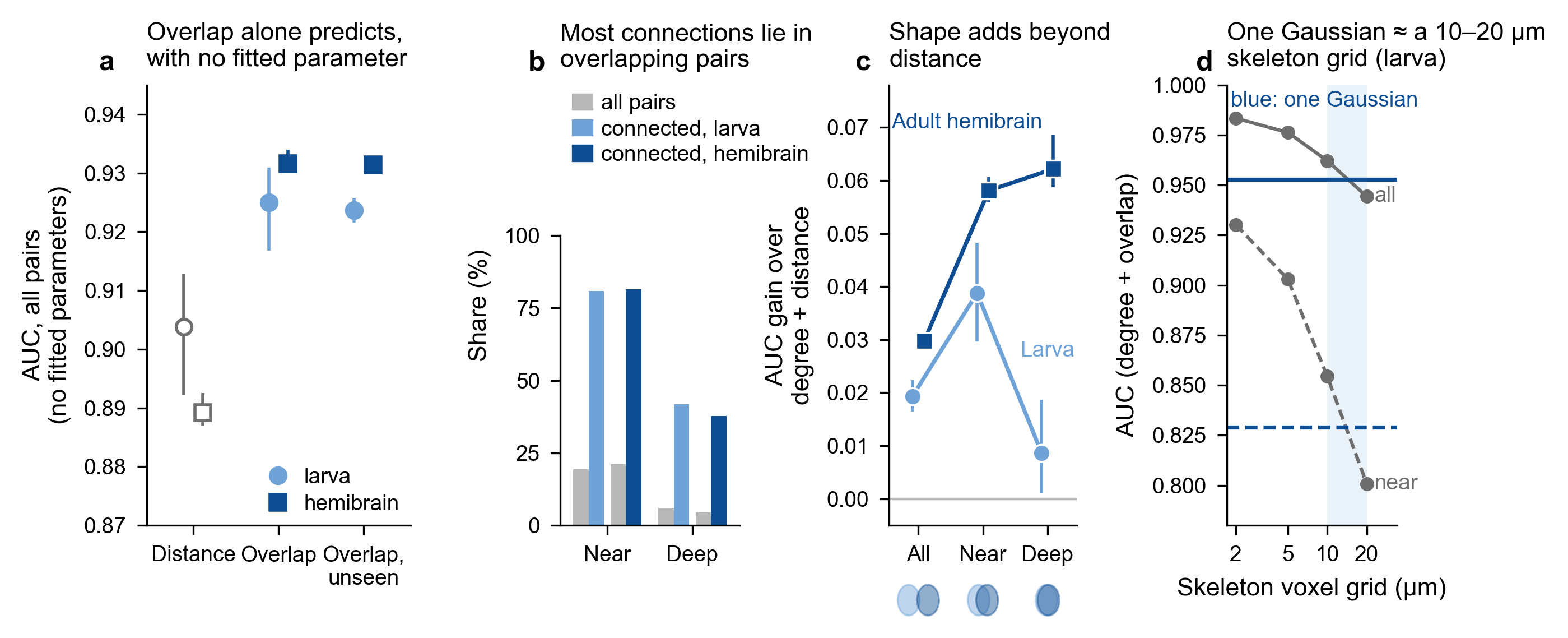}
\caption{\textbf{Figure 2. Overlap predicts fly wiring without connectivity.} \textbf{a}, AUC of overlap alone, with no fitted parameter, for known neurons and for neurons whose connections were all withheld (unseen), compared with distance alone. \textbf{b}, Share of pairs and of connections among near pairs (centre distance no greater than the combined spread of the two Gaussians) and deeply overlapping pairs (no greater than half of it), larva and adult hemibrain. \textbf{c}, AUC gain from adding overlap to a model of degree and a spline of centre distance, for all, near and deep pairs. Points, estimates; bars, 95\% cell-level bootstrap intervals. Icons below the axis show the overlap of each subset. \textbf{d}, Larva: AUC of models adding to degree either skeleton overlap computed on voxel grids of 2--20 µm (grey) or one Gaussian per neuron (blue line), for all and for near pairs. The shaded band marks the grid resolution that one Gaussian matches. Larva, 1,019 neurons; hemibrain, 25,883 neurons; connections of at least one synapse.}\label{fig2}
\end{figure}

Much of this accuracy reflects distance, because distant neurons rarely connect. To isolate shape, we added overlap to a model that already contained each neuron's number of partners (degree) and a flexible spline of centre distance (Methods). In the larva, shape then added little (AUC gain +0.019; Supplementary Table 2 and Appendix Fig. A1a). In the hemibrain, it added +0.030 over all pairs and +0.058 among near pairs, defined as pairs whose centres lie within the combined spread of their two Gaussians (Supplementary Table 2). Near pairs make up 21\% of hemibrain pairs but hold 82\% of its connections (Fig. 2b,c). With connections this rare (0.55\% of hemibrain pairs), AUC can hide how many top-ranked pairs are real: among as many top-ranked held-out pairs as there are connections, 26\% were connected when overlap was added to degree and distance, against 18\% without it, and the area under the precision--recall curve rose from 0.114 to 0.185 (Appendix Fig. A1b). These gains held for unordered pairs, when whole cell types rather than neurons were resampled, and without neurons near the volume boundary (Supplementary Table 3).

How much skeleton detail does one Gaussian replace? In the larva, we computed Peters'-rule overlap at the resolution of the skeleton itself, summing products of cable length within voxels 2--20 µm wide. Prediction weakened smoothly as voxels grew, and one Gaussian matched skeleton overlap at 10--20 µm (Fig. 2d). Choosing partners among close neighbours therefore depends on branch-level detail that nine numbers do not hold; a few Gaussians per neuron recover part of it (below).

\subsection{Cell-type geometry carries the signal}

Keeping each Gaussian's axis lengths but giving every neuron the same orientation lowered the hemibrain AUC by 0.037 (0.035--0.038) over all pairs and by 0.065 (0.063--0.069) among near pairs (Supplementary Table 2), and most of the gain beyond distance came from orientation rather than from size or axis lengths (Supplementary Table 3). Orientation matters, but whose? Fly cell types are defined largely by morphology\textsuperscript{11,14}, so we exchanged Gaussians between neurons of the same type (12,956 typed hemibrain neurons). Exchanging position and shape within types kept 93\% of the gain that overlap adds to degree (85\% among near pairs), and exchanging orientation within types kept 95\%, whereas exchanging orientation across all neurons kept 76\% (Fig. 3a and Appendix Table A1a). We then asked the question directly, by measuring AUC within strata of pairs. Among pairs that share the same sender type and receiver type, overlap added almost nothing beyond distance (AUC 0.610 without and 0.614 with overlap, an estimate dominated by a few large type pairs), whereas among pairs whose midpoints lie in the same 30-µm cube it added +0.036 (0.911 to 0.947), and only with real orientations (Appendix Table A1b). Likewise, a model that learns connection rates between pairs of types from connectivity reached an AUC of 0.993, and overlap raised it only to 0.994 (near pairs, 0.976 in both; Appendix Table A1a). Overlap therefore tells which types connect at a given place, not which members of two types connect. Conversely, the nine numbers identified a neuron's type among 224 hemibrain types with 83\% accuracy (shape alone 69\%, position alone 61\%, most common type 6\%; Fig. 3b), and among 19 coarse larval types with 84\%. The predictive signal is thus the geometry of cell types, recovered here without type labels or connectivity, which is what allows the rule to predict partners of neurons that have no type annotation and no known connections.

\begin{figure}[tbp]
\centering
\includegraphics[width=\textwidth,height=0.62\textheight,keepaspectratio]{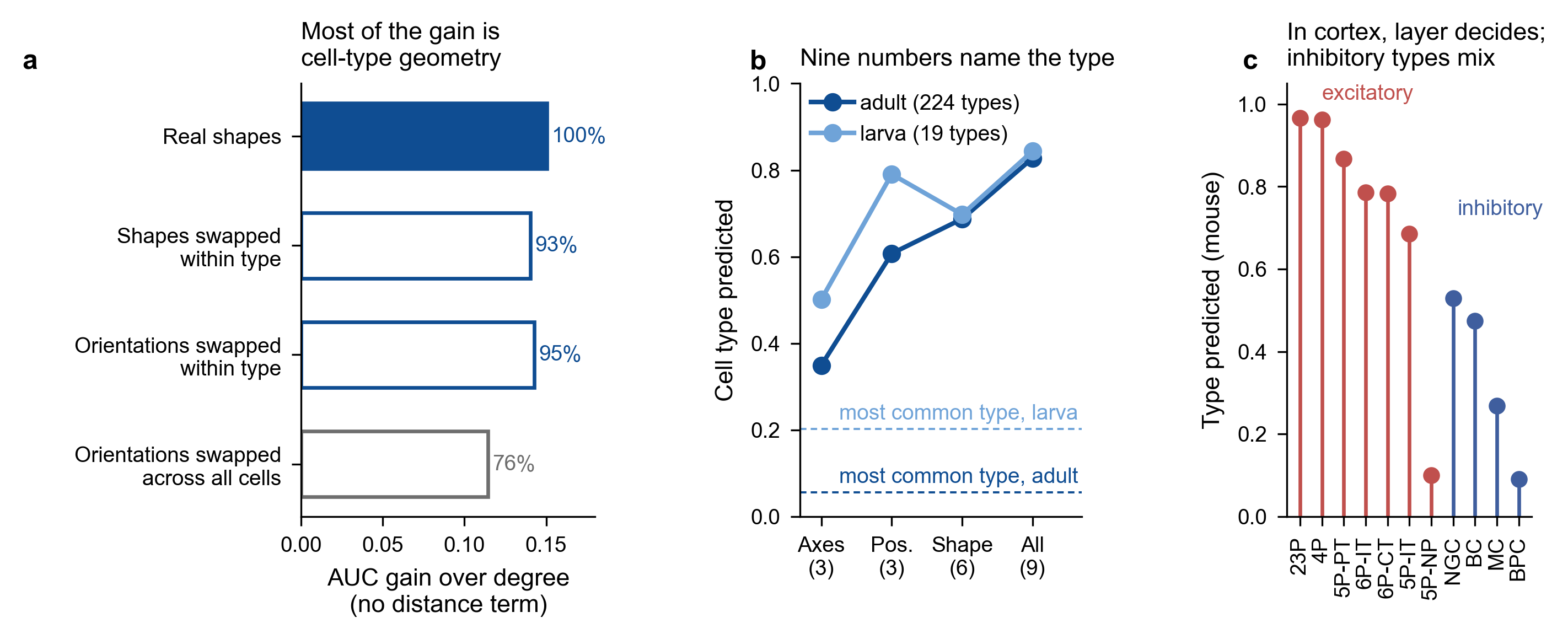}
\caption{\textbf{Figure 3. Most of the signal is the geometry of cell types.} \textbf{a}, Hemibrain neurons of types with at least five members (12,956 neurons): AUC gain over degree, without a distance term (unlike Figs 2 and 4), when the overlap is added with real Gaussians, with position and shape exchanged between neurons of the same type, with orientation exchanged within types, or with orientation exchanged across all neurons. Percentages, share of the real gain. All pairs, mean of three splits. For reference, a model of degree and connection rates between type pairs, learned from connectivity, reaches 0.993, and 0.994 with overlap added (Appendix Table A1a). \textbf{b}, Accuracy of predicting a neuron's cell type from Gaussian parameters (random forest, held-out neurons): axis lengths, position, shape including orientation, and all nine numbers; adult hemibrain (224 types with at least 10 members) and larva (19 coarse types). Dashed lines, always guessing the most common type. \textbf{c}, Mouse visual cortex, 11 manually labelled types (1,000 neurons): accuracy per type from the nine numbers. Red, excitatory types (23P and 4P, layer 2/3 and layer 4 pyramidal; 5P-IT, 5P-PT and 5P-NP, layer 5 intratelencephalic, pyramidal-tract and near-projecting; 6P-IT and 6P-CT, layer 6 intratelencephalic and corticothalamic); blue, inhibitory types (NGC, neurogliaform; BC, basket; MC, Martinotti; BPC, bipolar).}\label{fig3}
\end{figure}

Cortex differed. In mouse visual cortex\textsuperscript{12}, the nine numbers assigned 11 manually labelled cell types with 82\% accuracy, but mainly through cortical layer. The common excitatory types were recognized (layer 2/3 and layer 4 pyramidal cells, 97\% and 96\%; the rare layer 5 near-projecting cells were not, 10\%), whereas inhibitory types that share layers were recognized poorly (neurogliaform cells 53\%, basket cells 48\%, Martinotti cells 27\%, bipolar cells 9\%; Fig. 3c).

\subsection{A preregistered test confirms the gain}

The hemibrain analyses were exploratory. We therefore fixed the code, thresholds and decision rule before accessing any connectivity of a second adult fly, the FlyWire whole-brain connectome (FAFB, release 783)\textsuperscript{10,11}, and registered them (Methods; Appendix Table A2). The two primary hypotheses concerned near pairs with at least five synapses in the right central brain, the region covered by the hemibrain: that shape adds information beyond distance (H2; lower interval bound above 0.017) and that orientation matters (H4; above 0.020). Thresholds were set at half the hemibrain values, and the procedure was checked beforehand on synthetic connectivity (Methods).

The single registered analysis confirmed both hypotheses (Fig. 4a). Shape added +0.026 (0.023--0.027) beyond distance, and orientation added +0.029 (0.026--0.031), about 75\% of the hemibrain values at the same threshold of five synapses (+0.034 and +0.039). Among these near pairs, overlap alone reached an AUC of 0.811 (hemibrain, 0.804). The left central brain gave the same verdict (+0.027 and +0.030). The optic lobes, which the hemibrain does not contain, showed larger gains beyond distance (right, +0.062; left, +0.066). A model whose coefficients and spline knots were frozen on the hemibrain transferred to FlyWire without refitting: its AUC differed from that of the refitted model by 0.001, within the registered tolerance of 0.01 (Fig. 4b). Two secondary hypotheses were not supported. The gain was not larger among near pairs than among all pairs (H3). Pairs involving neurons without a hemibrain counterpart differed from matched pairs by more than the registered 0.02, but they were predicted better, not worse (AUC 0.862 versus 0.781; H6).

\begin{figure}[tbp]
\centering
\includegraphics[width=\textwidth,height=0.62\textheight,keepaspectratio]{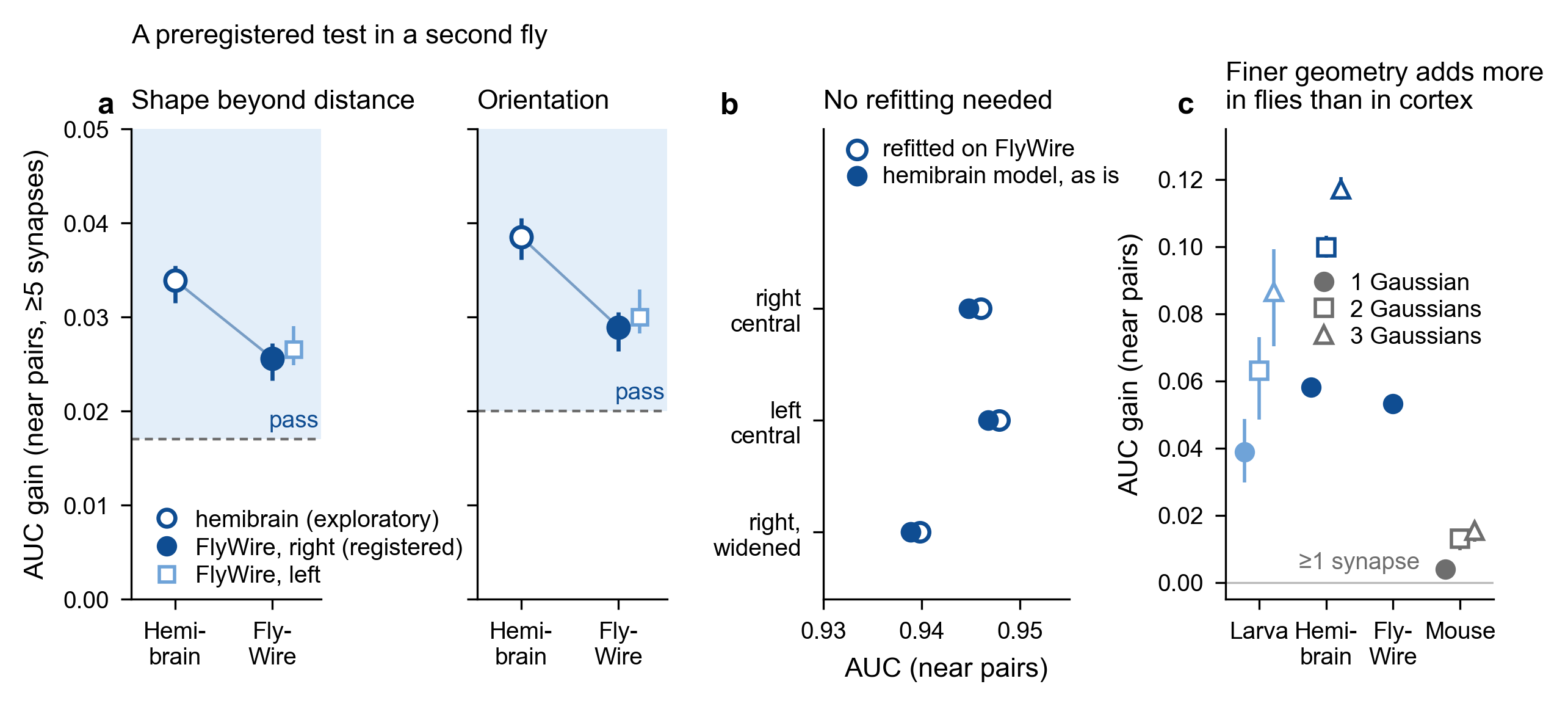}
\caption{\textbf{Figure 4. A preregistered test in a second fly, and mouse cortex.} \textbf{a}, The two primary preregistered hypotheses, near pairs with at least five synapses: AUC gain beyond distance (left) and from real over aligned orientations (right). Open circles, hemibrain (exploratory; the thresholds were set at half these values); filled circles, FlyWire right central brain, analysed once after registration; open squares, FlyWire left central brain. Shading, values above the registered threshold (dashed). \textbf{b}, AUC of the hemibrain model with frozen coefficients and spline knots applied to FlyWire without refitting (filled), and of the same model refitted on FlyWire (open), in three regions. \textbf{c}, AUC gain beyond distance among near pairs, connections of at least one synapse, with each neuron described by one Gaussian (filled circles) or by a mixture of two (squares) or three (triangles): larva, hemibrain, FlyWire (right central brain, one Gaussian only) and mouse visual cortex (axonal sender and dendritic receiver). Bars, 95\% cell-level bootstrap intervals.}\label{fig4}
\end{figure}

\subsection{Shape adds little in mammalian cortex}

In mouse visual cortex (1,259 proofread neurons, 1,036 senders with proofread axons), the overlap of axonal and dendritic Gaussians alone gave an AUC of 0.774, no better than distance alone (0.776), and added only +0.004 beyond distance among near pairs (Appendix Fig. A2). Many cortical axons branch in several layers, which one Gaussian averages into a single cloud. Describing each arbor by a mixture of up to three Gaussians raised this gain to +0.015 in mouse, but also to +0.087 in the larva and +0.117 in the hemibrain, so the difference between flies and cortex persisted, and grew, at every level of detail tested (Fig. 4c). A separate set of 857 senders whose axons were proofread after release v661 gave the same result (+0.000). Exploratory analysis of human temporal cortex\textsuperscript{13} suggested a larger contribution, but reconstruction errors that attach foreign axon fragments to senders can inflate overlap-based prediction, so we draw no conclusion from it (Supplementary Table 4).

\subsection{The same rule lets a circuit learn}

Can the rule also build a circuit that computes? The circuit uses the rule in its most restricted form: one coefficient per sender times overlap, with nothing for the receiver. This restricted form already describes fly wiring. In the hemibrain, a model with one factor per sender, set by its number of partners, and overlap predicted connections of at least five synapses with an AUC of 0.958, against 0.976 for a model that also knows each receiver's number of partners, and the same held in FlyWire (0.941 versus 0.966) and the larva (0.946 versus 0.953; Fig. 5a and Methods). Synapse counts followed the same form: in the hemibrain, one factor per sender, set by its cell type, captured all of the gain of a free parameter per sender (Appendix Fig. A3). In the hemibrain, the odds of connection scaled with overlap to a power near one (1.17 with both degrees, 1.09 with the sender's alone; larva, 0.78), close to the circuit's linear form. In the circuit, W\textsubscript{ij} = a\textsubscript{j} O\textsubscript{ij}, so W = O·diag(a). As O is symmetric and positive definite, W is similar to a symmetric matrix, so its eigenvalues are real for any signs of a, by construction rather than as a result of training (Appendix Fig. A4; Methods). The same symmetry yields a learning rule without separate feedback weights and so avoids the weight-transport problem of backpropagation\textsuperscript{20}: the backward pass needs W\textsuperscript{⊤} = diag(a)·O, so errors replayed backwards through the same overlaps, and multiplied by each unit's own coefficient, give the exact gradient (Appendix Fig. A4a and Supplementary Note 1; Methods).

\begin{figure}[tbp]
\centering
\includegraphics[width=\textwidth,height=0.62\textheight,keepaspectratio]{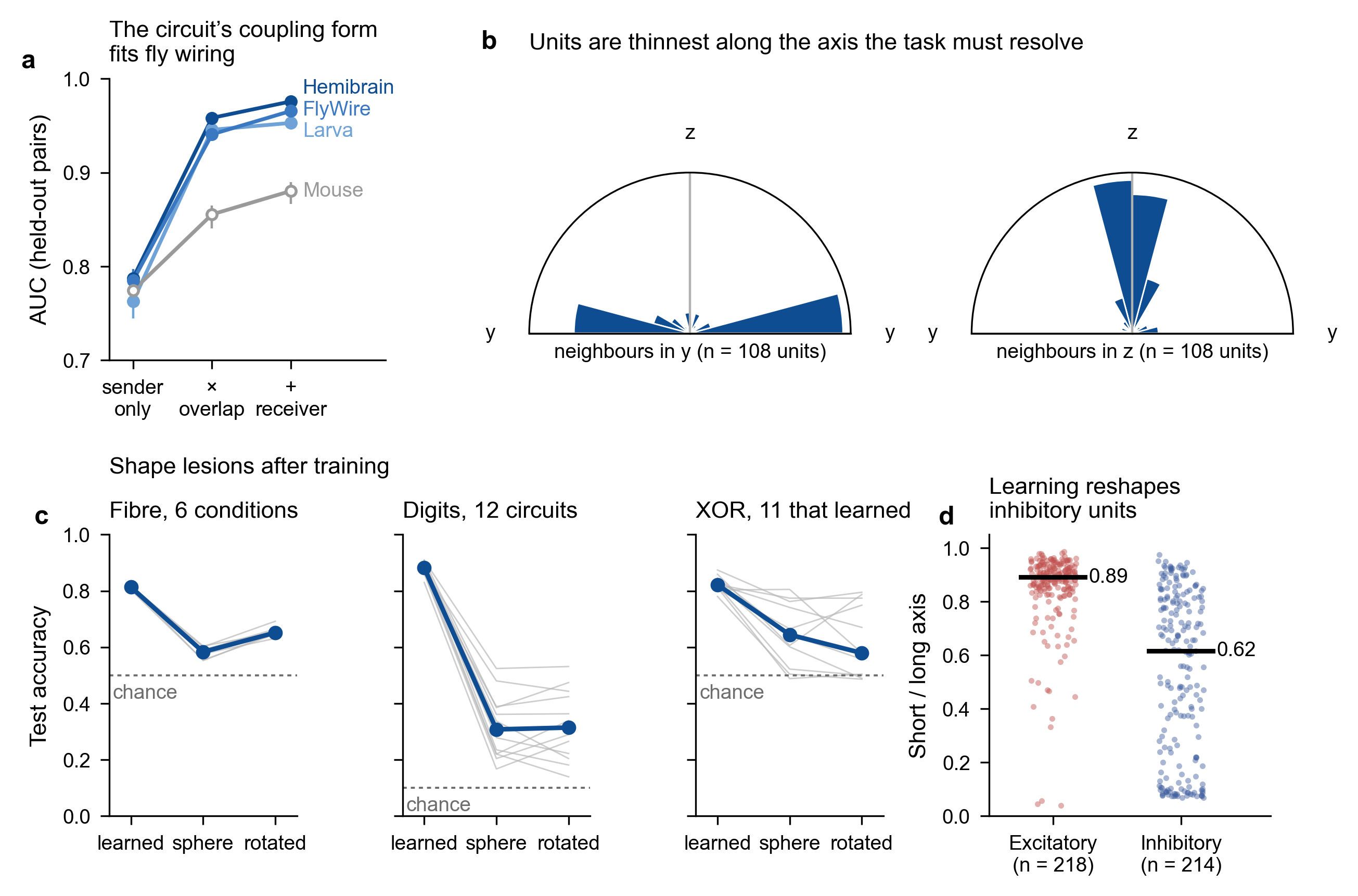}
\caption{\textbf{Figure 5. The same rule builds a circuit that learns.} \textbf{a}, The circuit's coupling form fits fly wiring. Held-out AUC of three models of wiring: the sender's number of partners alone; that plus log overlap, which is the circuit's form (one factor per sender times a power of overlap, no receiver term); and that plus the receiver's number of partners. All pairs; hemibrain and FlyWire right central brain, connections of at least five synapses; larva and mouse visual cortex (axonal sender and dendritic receiver Gaussians), at least one. Bars, 95\% cell-level bootstrap intervals. \textbf{b}, Direction of the thinnest axis of the units that receive most from fibres, projected on the fibre cross-section (y--z), weighted by the share of the axis lying in that plane; left, the task compares fibre rows neighbouring along y; right, along z (108 units each, 18 circuits). \textbf{c}, Test accuracy after training and after every unit was made a sphere of equal volume, or randomly rotated, without retraining; fibre task (6 conditions, 2 task directions × 3 seeds, each the mean of six circuits), handwritten digits (12 circuits) and delayed XOR (the 11 of 18 circuits that learned, final accuracy above 0.6). Grey lines, individual conditions (fibre task) or circuits; blue, median; dashed, chance. \textbf{d}, Short-to-long axis ratio of interior units in the six fibre-task conditions, by the sign of their sender coefficient; bars, medians. All units started as spheres (ratio 1); excitatory units changed little, and the difference reflects the reshaping of inhibitory units.}\label{fig5}
\end{figure}

We trained recurrent networks whose learned parameters were the positions and shapes of the Gaussians, the sender coefficients and the unit biases (Fig. 1e). Shapes moved along the Fisher metric of each Gaussian\textsuperscript{21}, without an adaptive optimizer (Methods). Networks learned to compare neighbouring bundles of input fibres (median over the 36 circuits 0.82, range 0.77--0.83; an ideal observer of all inputs reaches 0.93), a delayed XOR task that requires memory (11 of 18 circuits learned, accuracy 0.78--0.87; the rest stayed at chance) and handwritten digits (median 0.88, range 0.83--0.91, 12 circuits; Appendix Table A3). Dense recurrent networks with the same number of learned parameters, trained with Adam, did better on the XOR and digit tasks (0.87 and 0.96). Part of the gap lay in the update rule: trained with Adam instead, the same Gaussian circuits reached 0.85--0.86 in the fibre task (Methods).

\subsection{The task sets the shapes}

In the fibre task, units became thinnest along the axis that the task had to resolve. When the two bundles to be compared were neighbours along \emph{y}, the thin axes of the units receiving most from fibres pointed along \emph{y} (alignment 0.74--0.97). When they were neighbours along \emph{z}, the thin axes pointed along \emph{z} (0.73--0.94; Fig. 5b). The same orientations emerged when the circuits were trained with Adam (alignment 0.97--0.99). Orientation was thus set by the geometry of the task, not by the coordinate axes or the update rule.

\subsection{Shape is part of the learned solution}

Learning shape mattered. Circuits whose units were held as spheres, so that only positions, coefficients and biases were learned, reached 0.61--0.63 in the fibre task, against 0.80--0.82 when shapes were learned too (condition means; Methods). After training, replacing every unit by a sphere of equal volume, without retraining, lowered accuracy from 0.81 to 0.58 in the fibre task (medians of condition means), from 0.88 to 0.31 for digits, and from 0.82 to 0.64 in the XOR circuits that had learned, and random rotations of the shapes had similar effects (Fig. 5c and Appendix Table A3). These lesions alone do not single out shape: random changes to the couplings of the same overall size lowered fibre-task accuracy as much (median over 36 circuits, 0.57, against 0.60 for spheres in the same circuits), although changes proportional to the existing couplings lowered it less (0.75; Methods). Shape changes were not spread evenly across units. All units started as spheres; excitatory units changed little (short-to-long axis ratio, median 0.89, 218 units), whereas inhibitory units flattened into plates (median 0.62, 214 units; Fig. 5d), and excitatory units were the rounder ones in all 36 circuits (two-sided Wilcoxon signed-rank test across circuits, P = 3 × 10\textsuperscript{−11}). In these circuits, then, learning reshaped mainly the inhibitory units. We asked whether fly inhibitory neurons are also flatter, in a second preregistered analysis of FlyWire (Methods and Supplementary Note 3; 6,319 cell types). GABAergic types were not flatter than cholinergic types; if anything they were rounder (difference in log short-to-long ratio, +0.07; 95\% interval, 0.04--0.10), so the prediction was not supported. The registered verdict was inconclusive, because the registered rule required the interval to clear a margin of 0.05 in either direction.

\section{Discussion}

Coarse neuronal geometry, one Gaussian per neuron coupled by overlap, served here in two roles. This geometry predicted much of fly wiring without any connectivity, with an orientation-dependent contribution beyond distance that held in a preregistered test on a second animal. And, with one coefficient and one bias per unit, it sufficed as the learnable structure of recurrent networks whose gradients can be computed exactly. Peters' rule is usually applied at the resolution of the skeleton; our results place it on a scale of resolution, with one Gaussian corresponding to a grid of 10--20 µm, and show that much of what it predicts survives this coarsening in flies.

In flies, the signal was mostly the geometry of cell types. Of the three levels at which Peters' rule has been formulated\textsuperscript{8}, our predictions were made at the level of individual pairs, but most of their power came from the type level showing through in individual pairs. In a system wired by overlap, partners are fixed by geometry, so units with the same role are expected to share a shape. The circuits fit this view, but their shapes should not be read as a model of fly neuron shapes. Only the inhibitory units were strongly reshaped, into plates that served one narrow comparison, whereas fly GABAergic neurons were, if anything, rounder than cholinergic ones. Many of them are local or wide-field interneurons that inhibit whole regions\textsuperscript{22,23}, a role better served by broad arbors, and their shapes are also set by development, wiring cost and the many functions each neuron serves, none of which the circuits include. Flattening in the circuits may therefore follow a unit's role, taking the difference between neighbouring inputs, rather than the sign of its output; if so, the prediction for flies is that neurons that discriminate adjacent layers or columns are thin along that axis, which remains to be tested.

The same view suggests where overlap should fail. Types that share the same space cannot choose partners by geometry. Mouse cortex is such a case: inhibitory types share layers, the nine numbers did not separate them, and shape added almost nothing beyond distance. In the same dataset, neurons with similar visual responses connect more often than their axon--dendrite proximity predicts\textsuperscript{24}. Partner choice in cortex may therefore rely on a selectivity that coarse geometry does not carry. That one Gaussian averages away layer-specific arbors explains only part of the difference, which persisted with three Gaussians per arbor. Within the resolutions tested, cortex and fly therefore differ in how much geometry specifies partners.

Finer descriptions predict wiring better. Skeleton overlap at 2 µm and models that read skeleton detail\textsuperscript{15} outperform one Gaussian among close neighbours, and contact area does so in the worm\textsuperscript{16}. Treating arbors as smooth density clouds is not new either: such clouds have been used to estimate type-averaged contacts in cortex\textsuperscript{25}. One Gaussian is not a replacement for these descriptions but the shortest one that retains most of the signal for individual pairs, and its value lies in being the same object in a connectome and in a circuit. Connectome-constrained models take measured connectivity and learn single-neuron parameters\textsuperscript{17,18}, and spatially embedded networks penalize wiring by distance\textsuperscript{26}. In the circuits here, geometry is itself the parameter that learning changes, and connectivity follows from it; earlier work instead read a geometry out of learned recurrent weights\textsuperscript{27}. Because the backward pass reuses the forward overlaps, no weights need to be transported, and because each unit carries only a Gaussian, a coefficient and a bias, the number of learned parameters grows with the number of units rather than with the number of connections, although the coupling among interior and output units is full rank because the overlap is positive definite. The same form builds in Dale's principle, because one signed coefficient per sender makes every unit purely excitatory or inhibitory. Gradients have been obtained without a separate backward pathway before: equilibrium propagation does so for static inputs in energy-based networks with symmetric weights\textsuperscript{28}, and echo methods rerun a time-reversible system instead of storing its activity\textsuperscript{29,30}. Replay in a reversible recurrent network has also been proposed as a biological basis for backpropagation through time\textsuperscript{31}. In these approaches the symmetry or reversibility is assumed or has to be learned. Here the symmetry has a geometric origin, because two shapes overlap equally in both directions, and it holds together with Dale's principle; but our circuits are leaky and not time-reversible, so activity must be stored for the backward pass.

Three kinds of limits apply. First, coarse geometry misses what it averages away. Within pairs of cell types, overlap did not predict which members connect, a choice that depends on branch-level detail that one Gaussian lacks, and in the larva one Gaussian added little beyond distance, although a mixture of three added more. Shape also added more among near pairs than among all pairs in the hemibrain (Fig. 2c) but not in FlyWire (H3), so we do not claim that it matters especially for close neighbours. Second, the data are incomplete. The larval neurons are published reconstructions biased towards well-studied circuits, not the complete larval connectome\textsuperscript{9}, so larval values may not represent the whole brain; hemibrain neurons are truncated at the volume boundary, although excluding neurons near it changed the gains little (Supplementary Table 3); and the cortical volumes are fragments, so cortical values are lower bounds and comparisons of gains across species are approximate. Fly cell types were annotated partly with connectivity, which makes the type analyses somewhat circular, although the primary preregistered hypotheses did not depend on type labels. Third, the circuits are a proof of principle. They learned small tasks less accurately than dense networks and needed task-specific step sizes, and because W is similar to a symmetric matrix their linearized dynamics have no oscillatory modes, unlike the rotational dynamics of many biological circuits; conduction delays would be one way to add them. The symmetry on which the exact gradient rests comes from describing each unit by one Gaussian for both its inputs and its outputs; with separate axonal and dendritic Gaussians, as used here for cortex, overlap is no longer symmetric and the replayed gradient would be approximate. The circuits establish that learning is mathematically possible when no weight matrix is stored and couplings follow from geometry; they do not show that brains compute replayed gradients or update arbors along a Fisher metric. Within these limits, one rule written in nine numbers per cell predicts much of the wiring of two fly brains and is enough to build model circuits that learn.

\FloatBarrier
\FloatBarrier
\clearpage
\section{Methods}

\subsection{Datasets}

We used five connectomes (Supplementary Table 1). First-instar \emph{Drosophila} larva: 1,019 neurons with complete skeletons and 30,222 connected ordered pairs read from the FlyBrainLab database\textsuperscript{32}, which serves the published L1EM reconstructions\textsuperscript{33} (the 19 source papers are listed in Supplementary Table 5). Adult hemibrain v1.2 (ref. 14), from the same database: 25,883 named neurons (fragments excluded) and 3,707,221 connected ordered pairs, with cell-type labels. FlyWire FAFB release 783 (refs 10,11,34--36): proofread skeletons, synapse tables, annotations v3.2.0 with hemibrain-matched types, and neurotransmitter predictions\textsuperscript{37}, analysed only under the registered protocols. Mouse visual cortex, MICrONS minnie65 v661 (ref. 12): skeletons and synapse tables of 1,259 neurons with proofread dendrites, 1,036 of which have proofread axons, and manually labelled cell types for 1,000 neurons; for the 857 senders whose axons were proofread after v661, connectivity was taken from v1507. Human temporal cortex, H01 release c3 (ref. 13): exploratory only. A connection is an ordered pair with at least one synapse unless stated; the preregistered FlyWire wiring tests used at least five.

\subsection{Gaussians}

For each neuron, skeleton nodes were weighted by cable length. The Gaussian of neuron \emph{i} is the length-weighted mean μ\textsubscript{i} and covariance Σ\textsubscript{i} of node positions; synapse positions were not used. A floor of 1 µm² was added to the diagonal of every Σ. Mouse and human neurons also received separate axonal and dendritic Gaussians from compartment labels; mouse prediction used the axonal Gaussian of the sender and the dendritic Gaussian of the receiver. The overlap is O\textsubscript{ij} = (2π)\textsuperscript{−3/2} \textbar Σ\textsubscript{i} + Σ\textsubscript{j}\textbar{}\textsuperscript{−1/2} exp(−½ d\textsuperscript{⊤}(Σ\textsubscript{i} + Σ\textsubscript{j})\textsuperscript{−1} d), with d = μ\textsubscript{i} − μ\textsubscript{j}; we used log O\textsubscript{ij}. The normalized distance u\textsubscript{ij} = \textbar d\textbar{} / (tr Σ\textsubscript{i} + tr Σ\textsubscript{j})\textsuperscript{1/2} defined near pairs (u ≤ 1) and deep pairs (u ≤ 0.5), on the same scale for every dataset.

\subsection{Prediction and evaluation}

Overlap alone was scored as the AUC of log O, with no fitted parameter. Models were logistic regressions on ordered pairs with the features log(1 + out-degree) of the sender and log(1 + in-degree) of the receiver (degree); a cubic B-spline of log(1 + centre distance) with eight equally spaced knots (distance); and log O. The circuit form used log(1 + out-degree) of the sender and log O only; on the odds scale it is a sender factor times O raised to the power γ, where γ is the fitted coefficient of log O. In each of five splits, a random 20\% of pairs was held out; degrees were counted without the held-out connections, models were fitted on the remaining pairs, and AUCs were computed on held-out pairs and averaged over splits. Where a dataset had more than 3 million candidate pairs (hemibrain, FlyWire), we used 400,000 connected and 4 million random unconnected pairs, weighted in evaluation to restore the population ratio. The gain beyond distance is the AUC of degree + distance + log O minus that of degree + distance. Intervals are 2.5th and 97.5th percentiles over 200 bootstrap resamples of neurons, applied to the held-out pairs of the first split, with each pair weighted by the product of the resampling counts of its two neurons; this respects the dependence between pairs that share a cell. For unseen neurons, in each of five splits, 20\% of neurons were hidden entirely: degrees and models used only pairs among the remaining neurons, and pairs between a hidden and a known neuron were scored.

\subsection{Skeleton overlap on voxel grids}

In the larva, cable length of each neuron was binned into cubic voxels of side 2, 5, 10 and 20 µm. The skeleton overlap of a pair is the sum over voxels of the product of their cable lengths. Models of degree + log(1 + skeleton overlap) were compared with degree + log O, and with degree + NBLAST similarity\textsuperscript{38} (navis 1.10.0), by the same split and evaluation (Appendix Fig. A1a).

\subsection{Gaussian mixtures}

Each skeleton (mouse: the axon of senders and the dendrites and soma of receivers; larva and hemibrain: whole neurons) was resampled at most every 2 µm, each point carrying the cable length it represents. With one component, the length-weighted mean and covariance were used, which reproduce the single Gaussians. With two or three, a Gaussian mixture with full covariances (scikit-learn; 1 µm² added to the diagonal) was fitted to up to 4,000 points drawn in proportion to cable length. The overlap of two mixtures is the integral of the product of their densities, the weighted sum of the overlaps of all pairs of components, and its logarithm replaced log O in the same models, splits and bootstrap as above (Supplementary Table 6). A mixture of K Gaussians has 10K − 1 numbers.

\subsection{Synapse numbers}

The number of synapses of each ordered pair was fitted with Poisson regression whose log mean was the sum of an intercept, log O, the log cable length of the receiver and a sender term: none, the log cable length of the sender, its cell type, cell type plus length, or a free parameter per sender. In mouse, axonal length of the sender and dendritic length of the receiver were also used. Fits used Adam (step 0.05, 800 steps), with a small quadratic penalty (10\textsuperscript{−3}) on free parameters and inverse sampling weights where pairs were sampled. The share of the free-sender gain reached by a sender term is (L\textsubscript{term} − L\textsubscript{none})/(L\textsubscript{free} − L\textsubscript{none}), where L is the held-out log-likelihood (three splits). Cell types were annotated fine types (hemibrain), coarse types (larva) and coarse types predicted from soma and nucleus features (mouse, table aibs\_soma\_nuc\_metamodel\_preds\_v117).

\subsection{Orientation and type controls}

Aligned orientation: each Σ\textsubscript{i} was rebuilt from its own eigenvalues and the eigenvectors of the mean covariance, so every neuron keeps its axis lengths but all share one orientation. Within-type exchanges permuted parameters among neurons of the same type (types with at least five members; hemibrain v1.2 labels): position and shape together, position alone, or orientation alone (the eigenvectors of Σ, keeping each neuron's eigenvalues and μ). Across-type exchanges permuted orientations among all typed neurons. Each exchange was added to degree and evaluated on pairs between typed neurons over three splits, as above. Random orientation: each Σ was rotated by an independent uniformly random rotation, keeping its eigenvalues. Decomposition: to degree + distance we added, in turn, log u; the log overlap of spheres of equal volume (size); that of aligned Gaussians (axis lengths); and that of the real Gaussians (orientation), and report the successive gains. Robustness checks (Supplementary Table 3): unordered pairs, counted as connected in either direction and modelled with total degrees; a bootstrap that resamples whole cell types instead of neurons; and exclusion of the 10\% or 20\% of neurons whose centroids lie closest to the hull of all centroids, a proxy for truncation at the volume boundary. The exponent of overlap is the coefficient of log O in a model with both degrees and log O, or with the sender's degree and log O, with intervals from 50 refits on cell-level bootstrap resamples. Within-stratum AUC was computed separately in each stratum (same sender type and receiver type; same 30-µm cube containing the pair's midpoint; or both) and pooled with weights equal to the product of positives and negatives in the stratum, which is the AUC conditional on the stratum. Raw scores (distance, overlap and its controls) were evaluated on all pairs; model scores on the held-out pairs of one split. Intervals are 2.5th and 97.5th percentiles over 200 resamples of strata. Precision at R is the precision among as many top-ranked held-out pairs as there are connected held-out pairs, with sampling weights; calibration error is the weighted mean absolute difference between predicted and observed rates over deciles of a logistic model fitted with sampling weights. Type classification used random forests (300 trees) with stratified fivefold cross-validation, repeated three times, on the feature sets: axis lengths (log eigenvalues of Σ); position (μ); shape (the six unique elements of the matrix logarithm of Σ); and all nine numbers. We used hemibrain types with at least 10 members (224 types), 19 coarse larval types and the 11 manual MICrONS labels.

\subsection{Preregistered FlyWire test}

Before accessing FlyWire connectivity, we registered the hypotheses, thresholds, code and the decision rule on OSF (Code availability). Gaussians were computed from FlyWire skeletons, and a dry run with synthetic connectivity, generated on FlyWire Gaussians with no shape effect or with planted effects, checked the code and calibrated power (Appendix Table A2b). A planted effect of half the hemibrain strength passed H2 but fell just below the H4 threshold (+0.019 against 0.020), so the test had little power for effects that small. A planted dependence on overlap twice as steep did not give a larger gain beyond distance (+0.027 against +0.029), because distance then absorbed more of it (AUC of degree + distance, 0.904 versus 0.864). Six hypotheses were registered for near pairs with at least five synapses (Appendix Table A2a). H1, overlap alone reaches an AUC of at least 0.774. H2 and H4 (primary), gains beyond distance and from real over aligned orientation, with lower 95\% bounds above 0.017 and 0.020. H3, the gain larger among near pairs than among all pairs. H5, the frozen hemibrain model within 0.01 AUC of the refitted model. H6, pairs with neurons lacking a hemibrain match predicted within 0.02 of matched pairs. The confirmatory region was the right central brain, defined by the neuropils covered by the hemibrain; the left central brain, a widened right central region and the optic lobes were registered as secondary. The registered notebook was run once; no deviations from protocol occurred. The test of inhibitory shapes was registered separately before transmitter labels were compared with shapes.

\subsection{Circuit model}

Circuits live in a unit cube. Each has receptor units (inputs, which send but do not receive), interior units and output units, each with a Gaussian, a signed sender coefficient a\textsubscript{j} and a bias. We index couplings by receiver and sender: W\textsubscript{ij} = a\textsubscript{j} O\textsubscript{ij} is the coupling to unit i from unit j, so W = O·diag(a), and receptor rows of W are zero. O is computed after adding an isotropic blur of 0.05² to each Σ. Units follow leaky dynamics, h ← (1 − α)h + α(W f(h) + b + x) + σξ with f = tanh, applied in four sub-steps per time step with sub-step rate α = 1 − 0.7\textsuperscript{1/4} = 0.085 (a leak of 0.3 per time step), and σ = 0.1; the response is the mean activity of the output units over an answer window. Interior units start as spheres (s.d. 0.25) at random positions, each with a positive or negative a with equal probability (218 excitatory and 214 inhibitory interior units over the 36 fibre circuits); output coefficients are positive. The volume of each unit is held fixed during learning, so learning changes its shape and orientation, not its size. With O symmetric and positive definite, W = O·diag(a) is similar to the symmetric matrix O\textsuperscript{1/2} diag(a) O\textsuperscript{1/2}, so its eigenvalues are real for any signs of a (Supplementary Note 1). In a trained fibre circuit, all eigenvalues were real (largest imaginary part, 0), against a largest imaginary part of 0.79 when each sender's weights were shuffled among receivers (Appendix Fig. A4b).

\subsection{Learning}

Errors were propagated backwards through time with W\textsuperscript{⊤} = diag(a)·O, computed from the sender coefficients and the same overlaps used in the forward pass, so no separate feedback matrix is stored (Supplementary Note 1). Gradients with respect to μ, Σ and a follow from the closed-form derivatives of O (Supplementary Note 2). Learned parameters were the positions, shapes, sender coefficients and biases of interior and output units, and receptor coefficients in the XOR and digit circuits; receptor positions and shapes were fixed. The replayed gradients were compared with automatic differentiation (PyTorch) before training, on the same inputs and noise and over the couplings that exist in the circuit: cosine similarity was 1.000 for coupling and bias gradients in every circuit checked (six fibre, six XOR and four digit circuits). Parameters were updated without an adaptive optimizer, each in its own natural geometry: Σ along the natural gradient under the Fisher metric of the Gaussian (Σ ← Σ − 2η Σ G Σ, with G the symmetrized gradient), which keeps Σ positive definite for small steps and makes the step independent of coordinates; μ by −η Σ g\textsubscript{μ}, so that each unit moves in units of its own extent; a multiplicatively, a ← a exp(−η sign(a) g\textsubscript{a}), which preserves each unit's sign; and biases by Euclidean steps. Two control trainings used the six fibre-task conditions: units held as spheres (positions, coefficients and biases learned with the same updates), and all parameters trained with Adam (learning rate 0.01; signs of a held fixed). These update rules are choices of optimization geometry, not models of biological plasticity. A single step size η per task was chosen from \{0.1, 0.3, 1, 3\} in a short trial run (fibre and XOR tasks 0.1, digits 1; bias steps scaled by 0.3 in the fibre task).

\subsection{Tasks}

Fibre task: 36 receptor fibres on a 6 × 6 grid in the \emph{y--z} cross-section, each a fixed needle-shaped Gaussian along \emph{x} (s.d. 0.6 along, 0.03 across), with 12 interior and 8 output units. On each trial every fibre received an independent strength drawn uniformly from {[}0, 1{]} plus noise (s.d. 0.3), and the circuit reported the sign of the difference between the summed strengths of two neighbouring rows of fibres, neighbours along \emph{y} in one condition and along \emph{z} in the other. Trials lasted 20 steps, with the answer read over steps 15--19 and a squared-error loss. Each task direction was trained for 6,000 steps (batches of 128) from three seeds with six circuits each, giving six conditions (2 directions × 3 seeds) and 36 circuits. As an implementation check, each condition was repeated in a world rotated about the cube's centre; because the overlap and the updates are invariant to rotation, these circuits reached the same accuracy and, after rotating back, the same orientations to the third decimal place. These repeats are not counted again. Delayed XOR: two groups of eight receptors carried the signs of two inputs with random strengths for steps 5--12; after a delay, the circuit reported their product over steps 18--29 of a 30-step trial (40 interior and 8 output units; squared-error loss; 3,000 steps; three seeds × six circuits). A circuit was counted as having learned XOR if its final accuracy exceeded 0.6; the 11 that did reached 0.78--0.87, and the other seven stayed at chance (0.48--0.51). Handwritten digits: 8 × 8 images (scikit-learn) on 64 receptors fixed at pixel positions, 128 interior and 10 output units, 10 time steps with the answer read over steps 6--9, a cross-entropy loss with temperature 3, a 70:30 train--test split and 1,500 steps (three seeds × four circuits). Accuracy was measured on fresh trials (fibre and XOR tasks) or on held-out images. Dense comparison networks had a free weight matrix, the same leak, noise and input presentation, a matched number of learned parameters and the same number of steps, and were trained with Adam (learning rate 0.01).

\subsection{Lesions and shape analysis}

After training, each unit's Σ was replaced by an isotropic Σ of equal determinant (sphere lesion), or rotated by an independent random rotation (rotation lesion), keeping μ and a; accuracy was measured without retraining. The thin axis of a unit is the eigenvector of its smallest eigenvalue; alignment is the mean absolute cosine between thin axes and the task axis, weighted by the share of each axis lying in the fibre cross-section. Matched perturbations: for each trained circuit, Gaussian noise was added to all couplings, either independently or in proportion to each coupling's magnitude, scaled to the same Frobenius norm as the change caused by the sphere lesion (median 36\% of the norm of W; three noise draws). The ideal observer computed the posterior probability that the summed strengths of the two rows differ in the required direction from all 20 noisy presentations of every fibre (truncated-normal posteriors), without the circuit's internal noise. Axis ratios were compared within each circuit (median of excitatory minus median of inhibitory units), with a two-sided Wilcoxon signed-rank test across the 36 circuits. The axis ratio is √(λ\textsubscript{min}/λ\textsubscript{max}). Interior units are those not designated as outputs.

\subsection{Statistics and reproducibility}

AUCs and gains are reported with 95\% cell-level bootstrap intervals; medians and ranges are given for circuits. No statistical method was used to predetermine sample size beyond the power calibration of the preregistered tests. The hemibrain, larva, mouse, human and circuit analyses are exploratory; the FlyWire wiring and shape hypotheses were preregistered, and the analysis of the second set of mouse senders was fixed before its connectivity was seen. Random seeds were fixed throughout.

\subsection{Use of large language models}

The study design, analysis plans and software code were developed with the assistance of large language models (Claude Opus 5.5 and Claude Fable 5.2, Anthropic), which were also used to help draft, edit and translate the manuscript. The author reviewed, tested and revised all code and text and takes full responsibility for the content.

\subsection{Data availability}

All connectomes are public: larva (L1EM published reconstructions via FlyBrainLab, refs 32,33), hemibrain (v1.2, neuprint.janelia.org; read here through FlyBrainLab), FlyWire (codex.flywire.ai, release 783), MICrONS (microns-explorer.org; v661, and v1507 for the 857 senders proofread later), H01 (h01-release.storage.googleapis.com). Gaussian parameters of the larval, hemibrain, FlyWire and MICrONS neurons, the result files and the source data of the figures are available on Zenodo (\url{https://doi.org/10.5281/zenodo.24857541}), under the licence of each source dataset (larva, CC BY-SA 4.0; hemibrain and MICrONS, CC BY 4.0; FlyWire, CC BY-NC 4.0); the record as a whole is released under CC BY-NC-SA 4.0. H01 Gaussians are not redistributed; they can be regenerated from the public H01 data with the code below.

\subsection{Code availability}

Code for Gaussians, prediction, the preregistered analyses, circuits and figures, as executed notebooks, is available in the same Zenodo record (\url{https://doi.org/10.5281/zenodo.24857541}). The preregistrations and their code archives are on OSF (\url{https://osf.io/d25ub} and \url{https://osf.io/w2eug}).

\section{References}

\begin{enumerate}
\def\labelenumi{\arabic{enumi}.}
\item
  Peters, A. \& Feldman, M. L. The projection of the lateral geniculate nucleus to area 17 of the rat cerebral cortex. I. General description. \emph{J. Neurocytol.} \textbf{5}, 63--84 (1976). \url{https://doi.org/10.1007/bf01176183}
\item
  Braitenberg, V. \& Schüz, A. \emph{Cortex: Statistics and Geometry of Neuronal Connectivity} 2nd edn (Springer, 1998). \url{https://doi.org/10.1007/978-3-662-03733-1}
\item
  Stepanyants, A. \& Chklovskii, D. B. Neurogeometry and potential synaptic connectivity. \emph{Trends Neurosci.} \textbf{28}, 387--394 (2005). \url{https://doi.org/10.1016/j.tins.2005.05.006}
\item
  Hill, S. L., Wang, Y., Riachi, I., Schürmann, F. \& Markram, H. Statistical connectivity provides a sufficient foundation for specific functional connectivity in neocortical neural microcircuits. \emph{Proc. Natl Acad. Sci. USA} \textbf{109}, E2885--E2894 (2012). \url{https://doi.org/10.1073/pnas.1202128109}
\item
  Reimann, M. W., King, J. G., Muller, E. B., Ramaswamy, S. \& Markram, H. An algorithm to predict the connectome of neural microcircuits. \emph{Front. Comput. Neurosci.} \textbf{9}, 120 (2015). \url{https://doi.org/10.3389/fncom.2015.00120}
\item
  Udvary, D. et al.~The impact of neuron morphology on cortical network architecture. \emph{Cell Rep.} \textbf{39}, 110677 (2022). \url{https://doi.org/10.1016/j.celrep.2022.110677}
\item
  Mishchenko, Y. et al.~Ultrastructural analysis of hippocampal neuropil from the connectomics perspective. \emph{Neuron} \textbf{67}, 1009--1020 (2010). \url{https://doi.org/10.1016/j.neuron.2010.08.014}
\item
  Rees, C. L., Moradi, K. \& Ascoli, G. A. Weighing the evidence in Peters' rule: does neuronal morphology predict connectivity? \emph{Trends Neurosci.} \textbf{40}, 63--71 (2017). \url{https://doi.org/10.1016/j.tins.2016.11.007}
\item
  Winding, M. et al.~The connectome of an insect brain. \emph{Science} \textbf{379}, eadd9330 (2023). \url{https://doi.org/10.1126/science.add9330}
\item
  Dorkenwald, S. et al.~Neuronal wiring diagram of an adult brain. \emph{Nature} \textbf{634}, 124--138 (2024). \url{https://doi.org/10.1038/s41586-024-07558-y}
\item
  Schlegel, P. et al.~Whole-brain annotation and multi-connectome cell typing of \emph{Drosophila}. \emph{Nature} \textbf{634}, 139--152 (2024). \url{https://doi.org/10.1038/s41586-024-07686-5}
\item
  The MICrONS Consortium. Functional connectomics spanning multiple areas of mouse visual cortex. \emph{Nature} \textbf{640}, 435--447 (2025). \url{https://doi.org/10.1038/s41586-025-08790-w}
\item
  Shapson-Coe, A. et al.~A petavoxel fragment of human cerebral cortex reconstructed at nanoscale resolution. \emph{Science} \textbf{384}, eadk4858 (2024). \url{https://doi.org/10.1126/science.adk4858}
\item
  Scheffer, L. K. et al.~A connectome and analysis of the adult \emph{Drosophila} central brain. \emph{eLife} \textbf{9}, e57443 (2020). \url{https://doi.org/10.7554/eLife.57443}
\item
  Goel, S. \& Varol, E. Connectoformer: predicting synaptic connectivity from neuron morphology. In \emph{Advances in Neural Information Processing Systems} (2026). \url{https://neurips.cc/virtual/2026/poster/153800}
\item
  Cook, S. J., Kalinski, C. A. \& Hobert, O. Neuronal contact predicts connectivity in the \emph{C. elegans} brain. \emph{Curr. Biol.} \textbf{33}, 2315--2320.e2 (2023). \url{https://doi.org/10.1016/j.cub.2023.04.071}
\item
  Lappalainen, J. K. et al.~Connectome-constrained networks predict neural activity across the fly visual system. \emph{Nature} \textbf{634}, 1132--1140 (2024). \url{https://doi.org/10.1038/s41586-024-07939-3}
\item
  Shiu, P. K. et al.~A \emph{Drosophila} computational brain model reveals sensorimotor processing. \emph{Nature} \textbf{634}, 210--219 (2024). \url{https://doi.org/10.1038/s41586-024-07763-9}
\item
  Eccles, J. C., Fatt, P. \& Koketsu, K. Cholinergic and inhibitory synapses in a pathway from motor-axon collaterals to motoneurones. \emph{J. Physiol.} \textbf{126}, 524--562 (1954). \url{https://doi.org/10.1113/jphysiol.1954.sp005226}
\item
  Lillicrap, T. P., Cownden, D., Tweed, D. B. \& Akerman, C. J. Random synaptic feedback weights support error backpropagation for deep learning. \emph{Nat. Commun.} \textbf{7}, 13276 (2016). \url{https://doi.org/10.1038/ncomms13276}
\item
  Amari, S. Natural gradient works efficiently in learning. \emph{Neural Comput.} \textbf{10}, 251--276 (1998). \url{https://doi.org/10.1162/089976698300017746}
\item
  Chou, Y.-H. et al.~Diversity and wiring variability of olfactory local interneurons in the \emph{Drosophila} antennal lobe. \emph{Nat. Neurosci.} \textbf{13}, 439--449 (2010). \url{https://doi.org/10.1038/nn.2489}
\item
  Lin, A. C., Bygrave, A. M., de Calignon, A., Lee, T. \& Miesenböck, G. Sparse, decorrelated odor coding in the mushroom body enhances learned odor discrimination. \emph{Nat. Neurosci.} \textbf{17}, 559--568 (2014). \url{https://doi.org/10.1038/nn.3660}
\item
  Ding, Z. et al.~Functional connectomics reveals general wiring rule in mouse visual cortex. \emph{Nature} \textbf{640}, 459--469 (2025). \url{https://doi.org/10.1038/s41586-025-08840-3}
\item
  Amirikian, B. A phenomenological theory of spatially structured local synaptic connectivity. \emph{PLoS Comput. Biol.} \textbf{1}, e11 (2005). \url{https://doi.org/10.1371/journal.pcbi.0010011}
\item
  Achterberg, J., Akarca, D., Strouse, D. J., Duncan, J. \& Astle, D. E. Spatially embedded recurrent neural networks reveal widespread links between structural and functional neuroscience findings. \emph{Nat. Mach. Intell.} \textbf{5}, 1369--1381 (2023). \url{https://doi.org/10.1038/s42256-023-00748-9}
\item
  Galtier, M. N., Faugeras, O. D. \& Bressloff, P. C. Hebbian learning of recurrent connections: a geometrical perspective. \emph{Neural Comput.} \textbf{24}, 2346--2383 (2012). \url{https://doi.org/10.1162/NECO_a_00322}
\item
  Scellier, B. \& Bengio, Y. Equilibrium propagation: bridging the gap between energy-based models and backpropagation. \emph{Front. Comput. Neurosci.} \textbf{11}, 24 (2017). \url{https://doi.org/10.3389/fncom.2017.00024}
\item
  López-Pastor, V. \& Marquardt, F. Self-learning machines based on Hamiltonian echo backpropagation. \emph{Phys. Rev.~X} \textbf{13}, 031020 (2023). \url{https://doi.org/10.1103/PhysRevX.13.031020}
\item
  Dauphin, A. S. \& Pourcel, G. Echo learning enables biologically plausible temporal credit assignment. In \emph{Advances in Neural Information Processing Systems} (2026). \url{https://neurips.cc/virtual/2026/poster/155692}
\item
  Cheng, H. \& Brown, J. W. Replay as a basis for backpropagation through time in the brain. \emph{Neural Comput.} \textbf{37}, 403--436 (2025). \url{https://doi.org/10.1162/neco_a_01735}
\item
  Lazar, A. A., Liu, T., Turkcan, M. K. \& Zhou, Y. Accelerating with FlyBrainLab the discovery of the functional logic of the \emph{Drosophila} brain in the connectomic and synaptomic era. \emph{eLife} \textbf{10}, e62362 (2021). \url{https://doi.org/10.7554/eLife.62362}
\item
  Ohyama, T. et al.~A multilevel multimodal circuit enhances action selection in \emph{Drosophila}. \emph{Nature} \textbf{520}, 633--639 (2015). \url{https://doi.org/10.1038/nature14297}
\item
  Zheng, Z. et al.~A complete electron microscopy volume of the brain of adult \emph{Drosophila melanogaster}. \emph{Cell} \textbf{174}, 730--743.e22 (2018). \url{https://doi.org/10.1016/j.cell.2018.06.019}
\item
  Buhmann, J. et al.~Automatic detection of synaptic partners in a whole-brain \emph{Drosophila} electron microscopy data set. \emph{Nat. Methods} \textbf{18}, 771--774 (2021). \url{https://doi.org/10.1038/s41592-021-01183-7}
\item
  Heinrich, L. et al.~Synaptic cleft segmentation in non-isotropic volume electron microscopy of the complete \emph{Drosophila} brain. In \emph{Medical Image Computing and Computer Assisted Intervention -- MICCAI 2018} 317--325 (Springer, 2018). \url{https://doi.org/10.1007/978-3-030-00934-2_36}
\item
  Eckstein, N. et al.~Neurotransmitter classification from electron microscopy images at synaptic sites in \emph{Drosophila melanogaster}. \emph{Cell} \textbf{187}, 2574--2594.e23 (2024). \url{https://doi.org/10.1016/j.cell.2024.03.016}
\item
  Costa, M., Manton, J. D., Ostrovsky, A. D., Prohaska, S. \& Jefferis, G. S. X. E. NBLAST: rapid, sensitive comparison of neuronal structure and construction of neuron family databases. \emph{Neuron} \textbf{91}, 293--311 (2016). \url{https://doi.org/10.1016/j.neuron.2016.06.012}
\end{enumerate}

\section{Author contributions}

H.F. conceived and designed the study, wrote the code, performed all analyses and wrote the paper.

\section{Competing interests}

The author declares no competing interests.

\section{Additional information}

\textbf{Supplementary information} (Supplementary Notes 1--3 and Supplementary Tables 1--6) follows the Appendix.

\textbf{Correspondence and requests for materials} should be addressed to Haruki Fukuda (Department of Forensic Medicine, Gunma University Graduate School of Medicine, 3-39-22 Showa-machi, Maebashi, Gunma 371-8511, Japan; e-mail \href{mailto:haruki1995@gunma-u.ac.jp}{\nolinkurl{haruki1995@gunma-u.ac.jp}}).

\clearpage
\section*{Appendix}
\addcontentsline{toc}{section}{Appendix}

\begin{figure}[!ht]
\centering
\includegraphics[width=\textwidth,height=0.62\textheight,keepaspectratio]{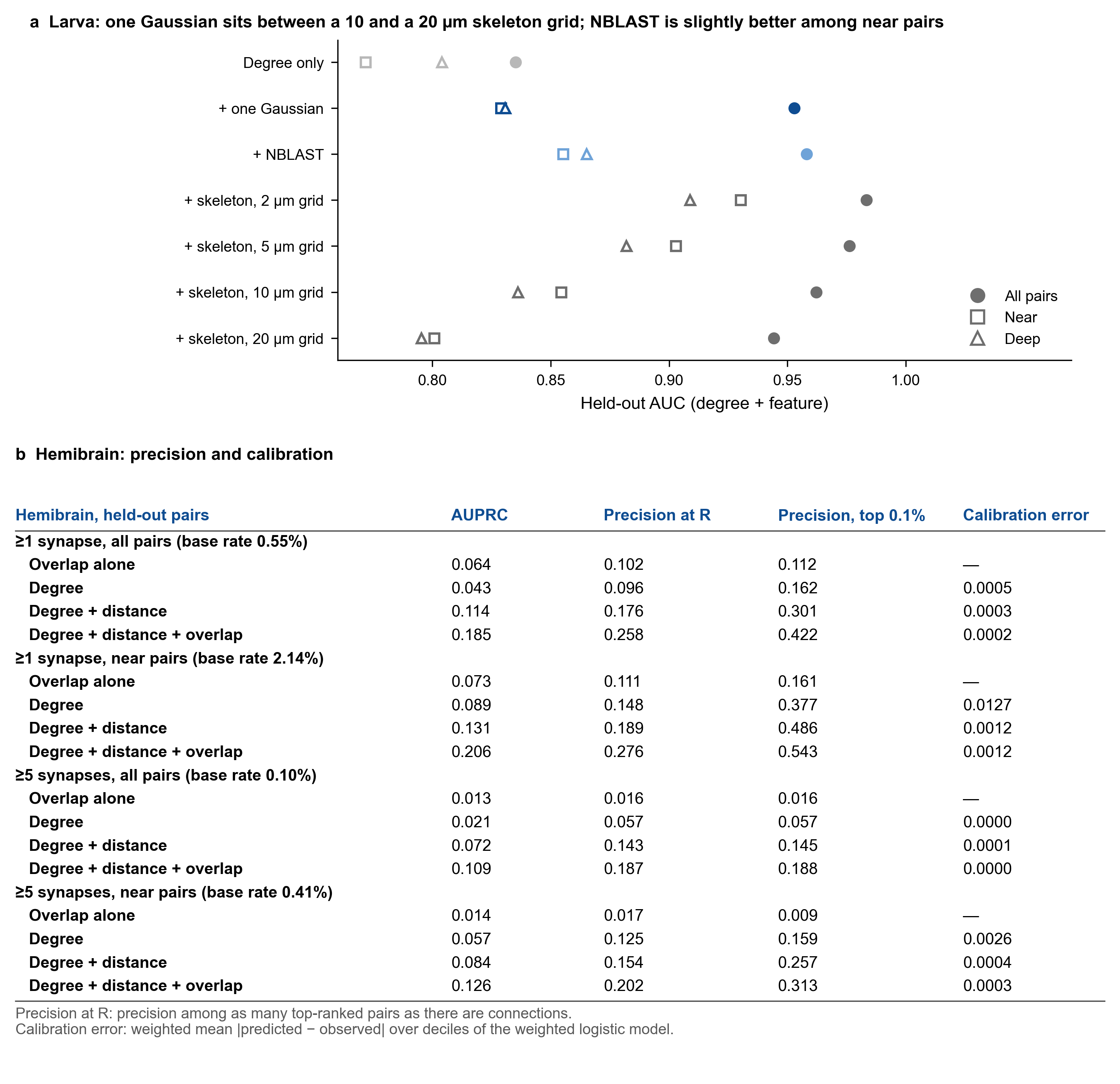}
\caption{\textbf{Appendix Figure A1. Finer geometry, precision and calibration.} \textbf{a}, Larva: held-out AUC of models adding one similarity feature to degree (one Gaussian, NBLAST morphological similarity, or skeleton overlap on voxel grids of 2--20 µm) for all, near and deep pairs. One Gaussian lies between the 10 and 20 µm grids for all and near pairs; NBLAST is slightly better among near pairs (0.855 versus 0.829). \textbf{b}, Hemibrain: area under the precision--recall curve, precision among as many top-ranked held-out pairs as there are connections, precision among the top 0.1\% of pairs and calibration error, with the base rate of connection, for all and near pairs and both synapse thresholds. The AUC of every model for all, near and deep pairs is given in Supplementary Table 2.}\label{ed1}
\end{figure}

\begin{figure}[!ht]
\centering
\includegraphics[width=\textwidth,height=0.62\textheight,keepaspectratio]{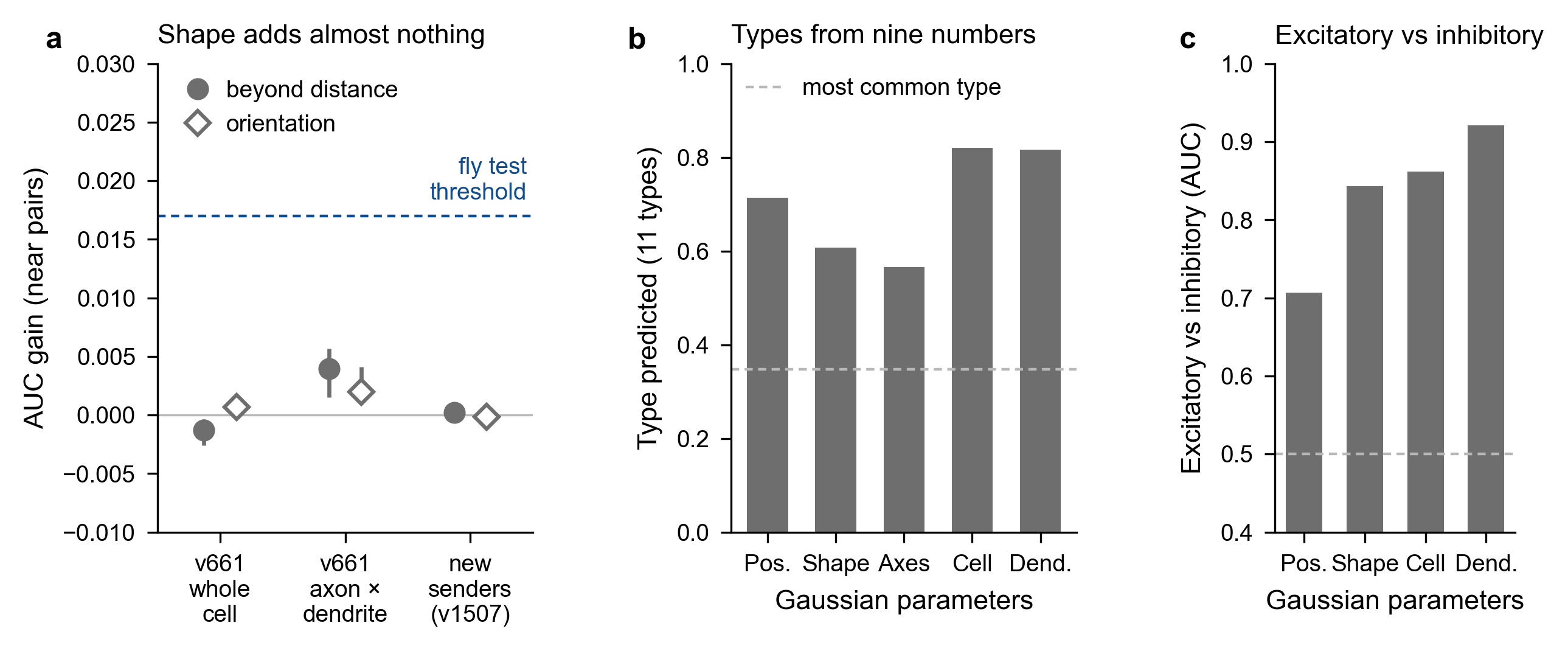}
\caption{\textbf{Appendix Figure A2. Mouse visual cortex.} \textbf{a}, AUC gain among near pairs beyond distance (filled) and from real over aligned orientation (open) for whole-cell Gaussians, axonal-sender × dendritic-receiver Gaussians, and 857 senders proofread after release v661 (whole-cell Gaussians); dashed line, the FlyWire H2 threshold. Bars, 95\% cell-level bootstrap intervals. \textbf{b}, Accuracy of predicting 11 manually labelled cell types from position, shape, axis lengths, the whole-cell Gaussian or the dendritic Gaussian; dashed line, the most common type. \textbf{c}, Separation of excitatory and inhibitory neurons (AUC) from the same parameters.}\label{ed2}
\end{figure}

\begin{figure}[!ht]
\centering
\includegraphics[width=\textwidth,height=0.62\textheight,keepaspectratio]{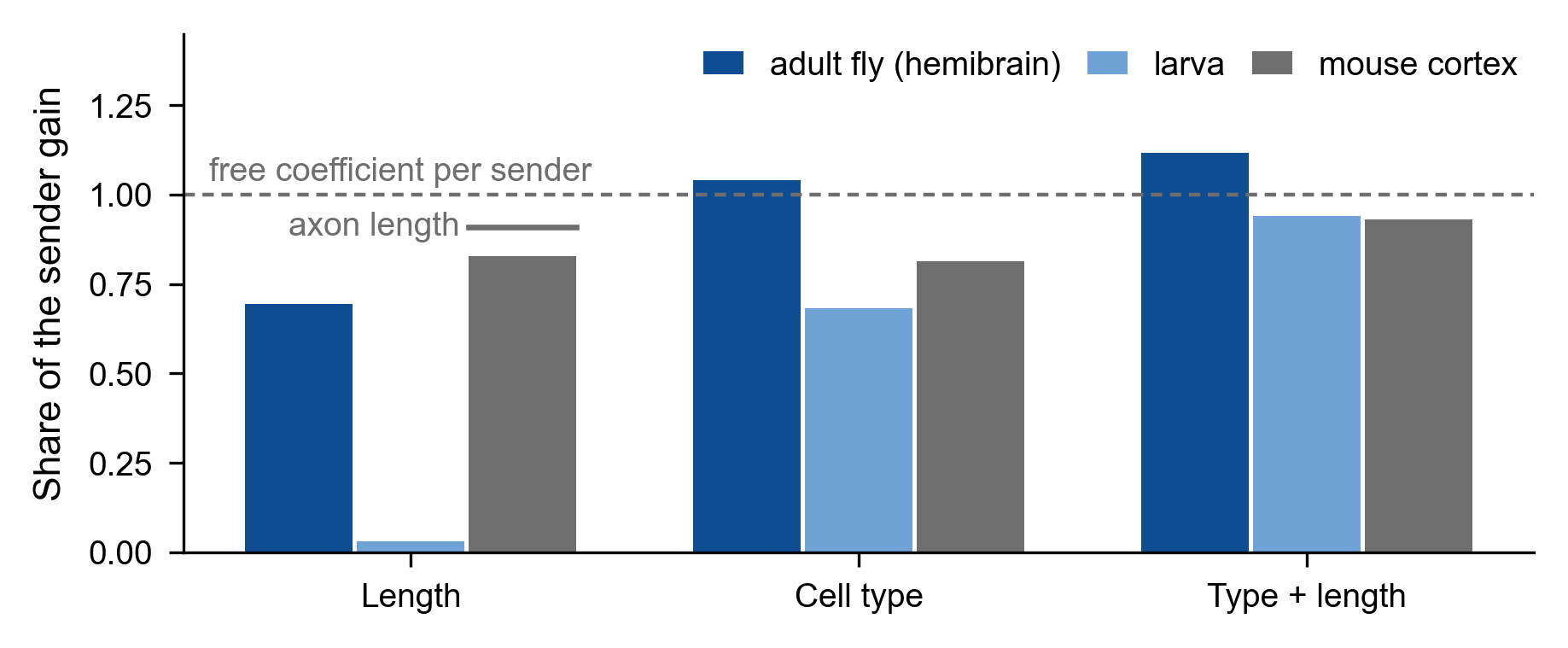}
\caption{\textbf{Appendix Figure A3. Synapse numbers.} Poisson models of the number of synapses of each ordered pair. Bars show the share of the held-out likelihood gain of a free parameter per sender that is reached instead by the sender's cable length, by its cell type, or by both. In the hemibrain, cell type reaches the full gain (1.04) and length less (0.69); in the larva, coarse types reach 0.68 and length 0.03. In mouse cortex, length (0.83; axonal length 0.91) and coarse cell type (0.81, types predicted from soma and nucleus features) do equally well, and together reach 0.93.}\label{ed3}
\end{figure}

\begin{figure}[!ht]
\centering
\includegraphics[width=\textwidth,height=0.62\textheight,keepaspectratio]{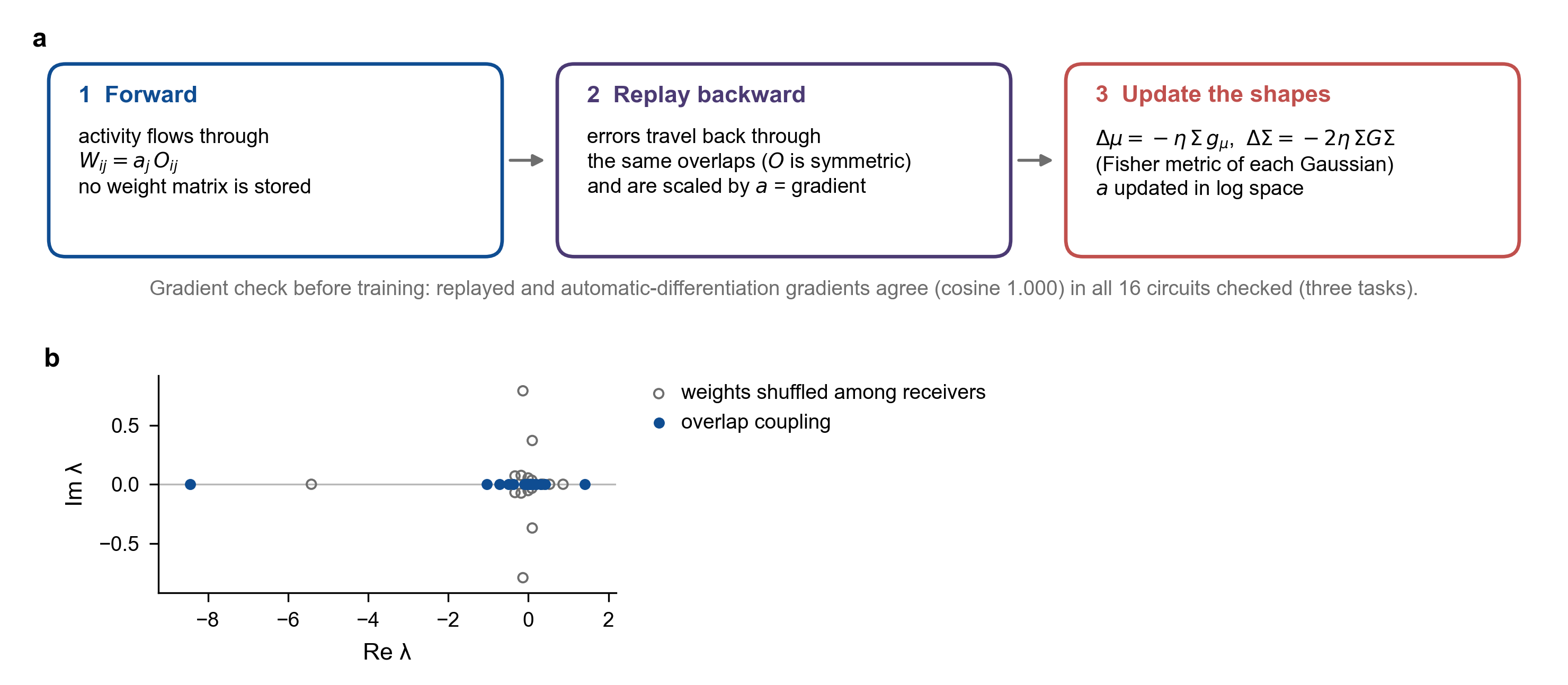}
\caption{\textbf{Appendix Figure A4. How the Gaussian circuit learns.} \textbf{a}, (1) Activity flows forwards through W\textsubscript{ij} = a\textsubscript{j} O\textsubscript{ij}; no weight matrix is stored. (2) Errors are replayed backwards through the same overlaps and multiplied by each unit's own coefficient, which gives the gradient because O is symmetric. (3) Shapes and positions move along the Fisher metric of each Gaussian, and coefficients in log space, preserving sign. \textbf{b}, Eigenvalues of the coupling matrix of one trained fibre-task circuit (blue) and of the same matrix with each sender's weights shuffled among receivers (grey); because W = O·diag(a) is similar to a symmetric matrix, its eigenvalues are real by construction.}\label{ed4}
\end{figure}

\begin{figure}[!ht]
\centering
\includegraphics[width=\textwidth,height=0.62\textheight,keepaspectratio]{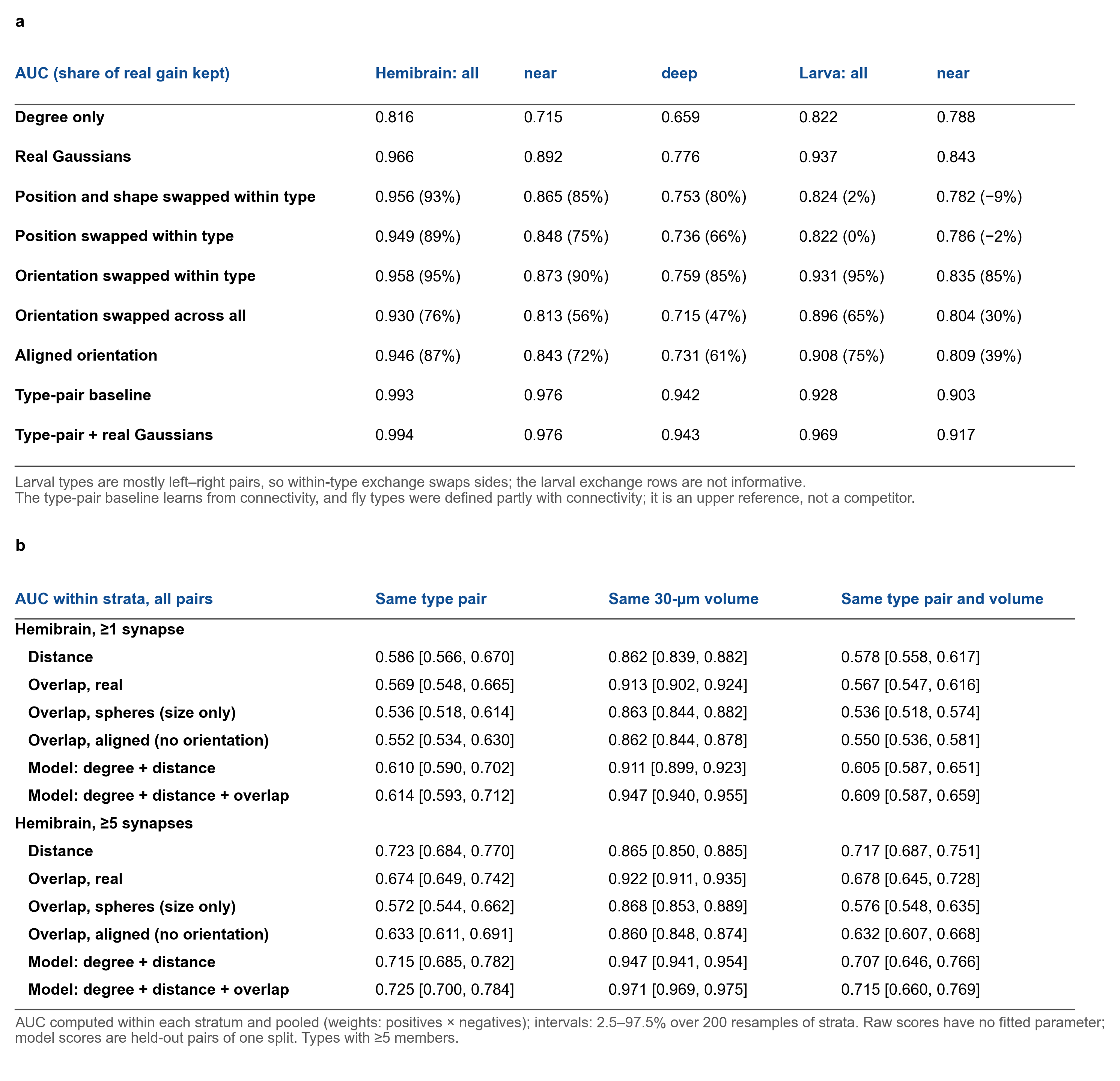}
\caption{\textbf{Appendix Table A1. Type controls.} \textbf{a}, AUC of degree plus overlap computed with real Gaussians or with Gaussians exchanged within types (position and shape, position alone, orientation alone) or with orientation exchanged across all typed neurons; in brackets, the share of the real gain over degree that is kept. Hemibrain, 12,956 neurons of types with at least five members; mean of three splits. The aligned-orientation row gives every neuron the same orientation; columns are all, near (u ≤ 1) and deep (u ≤ 0.5) pairs. In the larva, most types are left--right pairs, so within-type exchange swaps sides and is not informative. The type-pair baseline learns connection rates between types from connectivity and is an upper reference rather than a competitor. \textbf{b}, AUC within strata of pairs, hemibrain: pairs with the same sender and receiver types, pairs whose midpoints lie in the same 30-µm cube, or both; raw scores and held-out model scores, for connections of at least one and at least five synapses. Within type pairs, overlap adds little beyond distance; within local volumes, it adds, and only with real orientations.}\label{edt1}
\end{figure}

\begin{figure}[!ht]
\centering
\includegraphics[width=\textwidth,height=0.62\textheight,keepaspectratio]{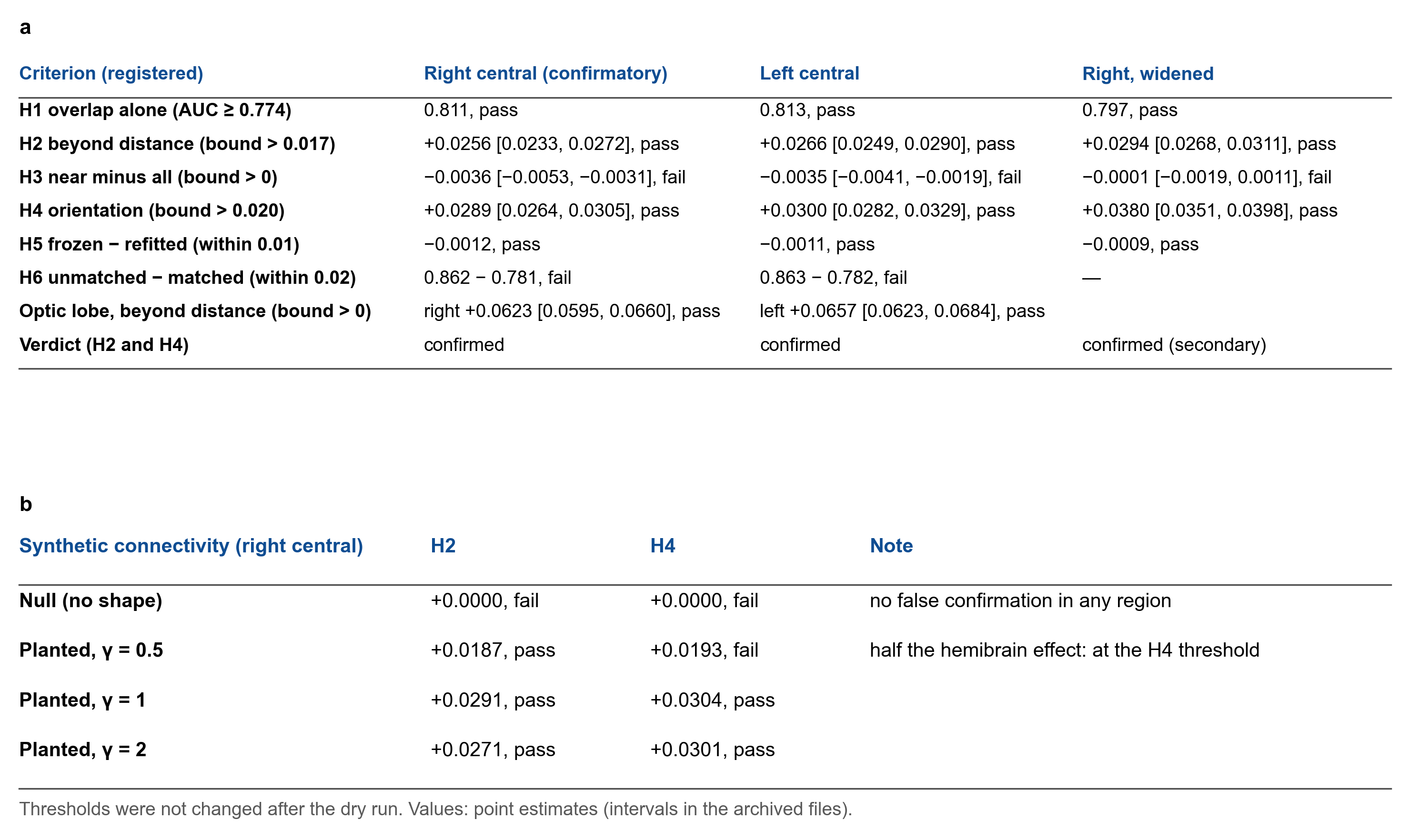}
\caption{\textbf{Appendix Table A2. Preregistered test in FlyWire.} \textbf{a}, Registered hypotheses H1--H6 with their thresholds, values and verdicts in the right central brain (confirmatory), the left central brain and a widened right central region (secondary), and gains beyond distance in the right and left optic lobes. \textbf{b}, Dry run before registration on FlyWire Gaussians with synthetic connectivity: no shape effect (null) or shape effects planted at half, one and two times the hemibrain strength. Thresholds were not changed after the dry run.}\label{edt2}
\end{figure}

\begin{figure}[!ht]
\centering
\includegraphics[width=\textwidth,height=0.62\textheight,keepaspectratio]{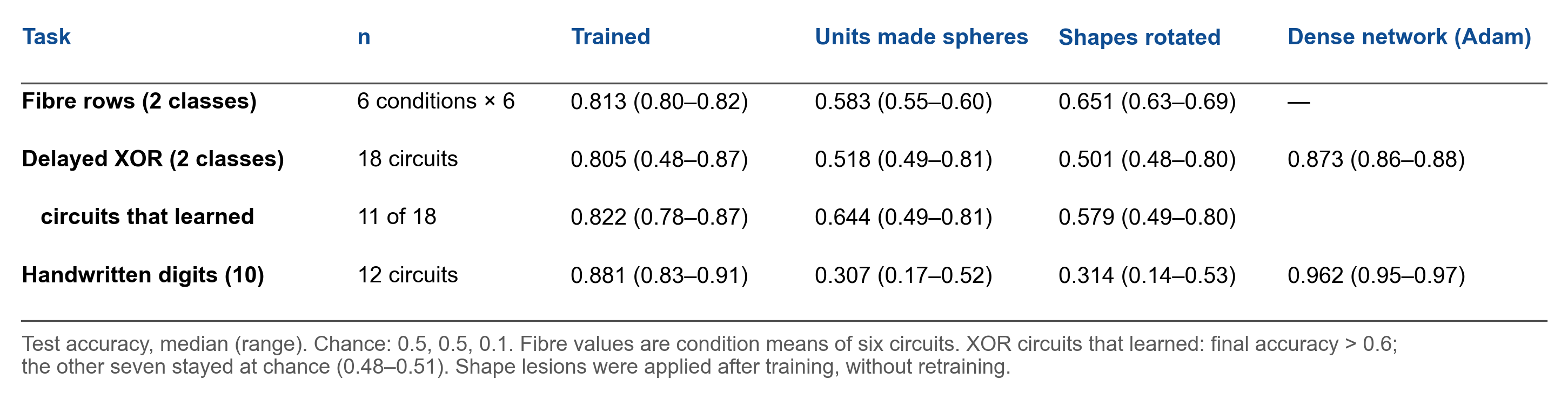}
\caption{\textbf{Appendix Table A3. The same circuit on three tasks.} Test accuracy (median and range) after training, after every unit was made a sphere of equal volume, and after random rotation of the shapes, without retraining: fibre task (6 conditions, each the mean of six circuits), delayed XOR (18 circuits, and the 11 that learned, with final accuracy above 0.6) and handwritten digits (12 circuits). Over the 36 individual fibre circuits, the median after training is 0.82 (0.77--0.83). Dense recurrent networks with matched numbers of learned parameters trained with Adam are shown for reference. Chance: 0.5, 0.5 and 0.1.}\label{edt3}
\end{figure}

\FloatBarrier
\clearpage
\section*{Supplementary Information}
\addcontentsline{toc}{section}{Supplementary Information}
Supplementary Notes 1--3 and Supplementary Tables 1--6.

\subsection{Supplementary Note 1. Real eigenvalues and the replay gradient}

\textbf{Set-up and index convention.} Unit j has a Gaussian (μ\textsubscript{j}, Σ\textsubscript{j}) and a sender coefficient a\textsubscript{j} \fbx{≠} 0. The overlap O\textsubscript{ij} = \fbx{∫} g\textsubscript{i}(x) g\textsubscript{j}(x) dx = N(μ\textsubscript{i} − μ\textsubscript{j}; 0, Σ\textsubscript{i} + Σ\textsubscript{j} + β²I), with β the blur, is the Gram matrix of the Gaussians g\textsubscript{i} in L²(\fbx{ℝ}³). It is symmetric and positive semidefinite, and positive definite when the Gaussians are distinct. Throughout, the first index is the receiver and the second the sender: the coupling to unit i from unit j is W\textsubscript{ij} = a\textsubscript{j} O\textsubscript{ij}, so W = O D with D = diag(a). Rows of receptors are set to zero, because receptors receive no recurrent input.

\textbf{Real eigenvalues.} Because O is positive definite, it has a symmetric positive definite square root, and O\textsuperscript{−1/2} W O\textsuperscript{1/2} = O\textsuperscript{1/2} D O\textsuperscript{1/2}, which is symmetric. W is therefore similar to a symmetric matrix and has only real eigenvalues, for any signs of a. The Jacobian of the dynamics, diag(s) W with positive slopes s, equals S O D with S = diag(s); it has the same eigenvalues as O D S = O diag(a \fbx{⊙} s), a matrix of the same form, so its eigenvalues are real as well. Numerically, the largest imaginary part of an eigenvalue of W was 0.0 in untrained and trained circuits, against 0.79 when each sender's weights were shuffled among receivers (Appendix Fig. A4b). Removing the diagonal of O breaks positive definiteness, and complex eigenvalues then appear.

\textbf{Replay gradient.} With sub-step rate α (0.085; Methods), the dynamics are h(t+1) = (1 − α) h(t) + α {[}W f(h(t)) + b + x(t){]} + noise, with f = tanh, and the loss L depends on output activity in an answer window. Let λ(t) = \fbx{∂}L/\fbx{∂}h(t). Backpropagation through time gives

λ(t) = (1 − α) λ(t+1) + α f\fbx{′}(h(t)) \fbx{⊙} {[}W\textsuperscript{\fbx{⊤}} λ(t+1){]} + (error injected at t),

with \fbx{∂}L/\fbx{∂}W\textsubscript{ij} = α Σ over t of λ\textsubscript{i}(t+1) f(h\textsubscript{j}(t)), and \fbx{∂}L/\fbx{∂}b\textsubscript{i} = α Σ over t of λ\textsubscript{i}(t+1). The backward step needs W\textsuperscript{\fbx{⊤}} λ = D O λ. Writing λ = D ν, that is, holding each unit's error divided by its own sender coefficient, entry j is a\textsubscript{j} Σ\textsubscript{i} O\textsubscript{ji} a\textsubscript{i} ν\textsubscript{i}, and the backward step becomes ν(t) = (1 − α) ν(t+1) + α f\fbx{′}(h(t)) \fbx{⊙} {[}O D ν(t+1){]} + (injected error) / a. Each unit thus sends a\textsubscript{i} ν\textsubscript{i} through the same overlaps O that carry forward activity, and each unit multiplies what it receives by its own slope; no separate feedback matrix is stored. Receptor rows are masked in both passes.

\textbf{Check.} Before training, the replayed gradients were compared with automatic differentiation (PyTorch) on the same inputs and noise, over the couplings that exist in the circuit. Cosine similarity was 1.000 for coupling and bias gradients in every circuit checked (six fibre, six XOR and four digit circuits). Receptor entries were masked in both.

\subsection{Supplementary Note 2. Derivatives of the overlap and the Fisher step}

\textbf{Derivatives.} For a pair (i, j) let d = μ\textsubscript{i} − μ\textsubscript{j} and M = Σ\textsubscript{i} + Σ\textsubscript{j} + β²I. Then

log O\textsubscript{ij} = −½ d\textsuperscript{\fbx{⊤}} M\textsuperscript{−1} d − ½ log det M − (3/2) log 2π,

\fbx{∂} log O\textsubscript{ij} / \fbx{∂}μ\textsubscript{i} = −M\textsuperscript{−1} d = −\fbx{∂} log O\textsubscript{ij} / \fbx{∂}μ\textsubscript{j},

\fbx{∂} log O\textsubscript{ij} / \fbx{∂}Σ\textsubscript{i} = \fbx{∂} log O\textsubscript{ij} / \fbx{∂}Σ\textsubscript{j} = ½ (M\textsuperscript{−1} d d\textsuperscript{\fbx{⊤}} M\textsuperscript{−1} − M\textsuperscript{−1}).

Given the replayed gradient G(j\fbx{→}i) = \fbx{∂}L/\fbx{∂}W(j\fbx{→}i), the gradients of the unit parameters follow by the chain rule through W(j\fbx{→}i) = a\textsubscript{j} O\textsubscript{ij}. In practice they were computed by differentiating the closed-form coupling matrix once per step with respect to μ, Σ and a, with G as the incoming gradient; this local step involves no backpropagation through time. The gradient of a sender coefficient is \fbx{∂}L/\fbx{∂}a\textsubscript{j} = Σ\textsubscript{i} G(j\fbx{→}i) O\textsubscript{ij}.

\textbf{Fisher step for shapes.} For a zero-mean Gaussian, the Fisher metric on covariances is \fbx{⟨}dΣ, dΣ\fbx{⟩} = ½ tr(Σ\textsuperscript{−1} dΣ Σ\textsuperscript{−1} dΣ). The steepest-descent direction in this metric is ΔΣ = −2η Σ G\textsubscript{Σ} Σ, where G\textsubscript{Σ} is the symmetrized Euclidean gradient. The step keeps Σ symmetric and, for small η, positive definite. It is also equivariant under rotations: if every Σ is replaced by RΣR\textsuperscript{\fbx{⊤}} and positions are rotated, the gradients rotate in the same way and so does the step. Circuits trained in a rotated world therefore follow the same trajectory up to rotation, which is why their accuracies and back-rotated orientations matched those of the original circuits to the third decimal place (Methods).

\textbf{Fixed volume.} In all circuits, interior and output units were parameterized as Σ = s\textsubscript{0}² exp(S − (tr S/3) I) with S symmetric and s\textsubscript{0} = 0.25, which fixes det Σ. After each Fisher step, the new Σ was mapped back to this form (eigen-decomposition, logarithm, removal of the trace), so learning changes shape and orientation but not volume. The sphere lesion of the main text replaces Σ by the sphere of the same determinant.

\textbf{Positions and coefficients.} The Fisher metric for the mean of a Gaussian is Σ\textsuperscript{−1}, so positions moved by Δμ = −η Σ g\textsubscript{μ}, in units of each unit's own extent. Coefficients were updated multiplicatively, a \fbx{←} a exp(−η sign(a) g\textsubscript{a}), which preserves each unit's sign (Dale's principle) and keeps a away from zero. Biases took Euclidean steps (scaled by 0.3 in the fibre task). No adaptive optimizer was used.

\subsection{Supplementary Note 3. Inhibitory shapes: preregistered test in FlyWire and larval transmitter shapes}

\textbf{Why it was tested.} In trained fibre-task circuits, inhibitory units flattened (median short-to-long axis ratio 0.62, 214 units) while excitatory units changed little from their initial spheres (0.89, 218 units; median distance from a sphere in log-shape space, 0.17 versus 0.70). We asked whether fly inhibitory neurons are also flatter, and registered the analysis before transmitter labels were compared with shapes (OSF, \url{https://osf.io/w2eug}).

\textbf{Design.} FlyWire release 783, proofread neurons of the central brain and optic lobes, annotations v3.2.0. Transmitter: the predicted top transmitter with confidence at least 0.5 (GABA, acetylcholine or glutamate). Unit of analysis: cell type (types with at least two neurons and at least 80\% agreement on transmitter; 6,319 types: 3,544 cholinergic, 1,638 glutamatergic, 1,137 GABAergic). Per neuron, the log short-to-long ratio ½ log(λ\textsubscript{1}/λ\textsubscript{3}) and log mid-to-long ratio ½ log(λ\textsubscript{2}/λ\textsubscript{3}) of Σ + 1 µm²·I, and log volume; per type, medians. Ordinary least squares of each ratio on GABA and glutamate indicators, log volume and region, with acetylcholine as reference; 95\% intervals from 2,000 bootstrap resamples of types. Margin Δ = 0.05 on the log scale. The primary hypothesis (H7) was supported if the upper bound for GABA on the log short-to-long ratio was below −Δ. A dry run with labels permuted among types (200 permutations) gave no false support, and a planted effect of −0.10 was detected in 90\% of permutations.

\textbf{Result.} GABAergic types were not flatter; if anything they were rounder: +0.071 (95\% interval, 0.041 to 0.101) on the log short-to-long ratio. The registered verdict is inconclusive, because the interval lies above zero but its lower bound does not exceed Δ. Secondary hypotheses were not supported: GABAergic types were not clearly more plate-like (log mid-to-long, +0.053; 0.024 to 0.079), and glutamatergic types were not flatter than cholinergic types (+0.018; −0.006 to 0.043). The GABA coefficient was +0.045 within the central brain and +0.520 within the optic lobes (descriptive).

\textbf{Larva (exploratory).} Among larval neurons with transmitter annotations (58 GABAergic, 374 cholinergic), the nine numbers separated GABA from acetylcholine well (AUC 0.97; fivefold cross-validation repeated three times), but position alone did nearly as well (0.96), largely because most cholinergic neurons are Kenyon cells and sensory neurons that occupy other regions. GABAergic neurons were smaller (two-sided Mann--Whitney U tests; P = 0.0001), with a mid axis closer to the long axis (P = 0.0009) and a slightly larger short-to-long ratio (P = 0.05). Within types the difference was inconsistent: GABAergic premotor neurons were flatter than cholinergic ones (0.21 versus 0.29), but GABAergic mushroom-body output neurons were rounder (0.27 versus 0.23).

\textbf{Reading.} In neither fly brain were inhibitory neurons flatter than excitatory ones. The circuit's sign-dependent shapes therefore are not a model of fly neuron shapes (main text, Discussion).

\subsection{Supplementary Table 1. Connectomes analysed}

Neurons, senders, connected ordered pairs, evaluated pairs and the role of each dataset in this study. * Sampled pairs, weighted by the inverse sampling fraction (Methods). FlyWire connected pairs count connections of at least five synapses; all others, at least one. Sources: Methods; licences: Data availability.

\begin{longtable}[]{@{}
  >{\raggedright\arraybackslash}p{(\columnwidth - 12\tabcolsep) * \real{0.1485}}
  >{\raggedright\arraybackslash}p{(\columnwidth - 12\tabcolsep) * \real{0.2079}}
  >{\raggedright\arraybackslash}p{(\columnwidth - 12\tabcolsep) * \real{0.1089}}
  >{\raggedright\arraybackslash}p{(\columnwidth - 12\tabcolsep) * \real{0.0594}}
  >{\raggedright\arraybackslash}p{(\columnwidth - 12\tabcolsep) * \real{0.1188}}
  >{\raggedright\arraybackslash}p{(\columnwidth - 12\tabcolsep) * \real{0.1089}}
  >{\raggedright\arraybackslash}p{(\columnwidth - 12\tabcolsep) * \real{0.2475}}@{}}
\toprule\noalign{}
\begin{minipage}[b]{\linewidth}\raggedright
System
\end{minipage} & \begin{minipage}[b]{\linewidth}\raggedright
Data
\end{minipage} & \begin{minipage}[b]{\linewidth}\raggedright
Neurons
\end{minipage} & \begin{minipage}[b]{\linewidth}\raggedright
Senders
\end{minipage} & \begin{minipage}[b]{\linewidth}\raggedright
Connected pairs
\end{minipage} & \begin{minipage}[b]{\linewidth}\raggedright
Evaluated pairs
\end{minipage} & \begin{minipage}[b]{\linewidth}\raggedright
Role
\end{minipage} \\
\midrule\noalign{}
\endhead
\bottomrule\noalign{}
\endlastfoot
\emph{Drosophila} larva & L1EM, published neurons & 1,019 & 1,019 & 30,222 & 1,037,342 & Exploratory \\
Adult fly, hemibrain & hemibrain v1.2 & 25,883 & 25,883 & 3,707,221 & 4,377,689* & Exploratory; fixed the pipeline \\
Adult fly, FlyWire & FAFB 783, right central brain & 16,161 & 16,161 & 331,460 & 4,326,224* & Preregistered test \\
& left central brain & 16,132 & 16,132 & 304,471 & 4,299,503* & Preregistered (within dataset) \\
& right / left optic lobe & 38,477 / 39,060 & & 556,990 / 470,055 & \fbx{≈}4.4 M* each & Preregistered generalization \\
Mouse visual cortex & MICrONS minnie65 v661 & 1,259 & 1,036 & 57,027 & 1,303,288 & Exploratory \\
Human temporal cortex & H01 c3 & 14,090 & 2,218 & 22,063 & 651,166* & Exploratory (Supplementary Table 4) \\
\end{longtable}

\subsection{Supplementary Table 2. AUC of every model, larva and hemibrain}

Held-out pairs, mean of five splits; 95\% cell-level bootstrap intervals for all pairs and for gains. Near: u \fbx{≤} 1; deep: u \fbx{≤} 0.5 (the preregistered definitions). Exploratory.

\begin{longtable}[]{@{}
  >{\raggedright\arraybackslash}p{(\columnwidth - 6\tabcolsep) * \real{0.2600}}
  >{\raggedright\arraybackslash}p{(\columnwidth - 6\tabcolsep) * \real{0.2100}}
  >{\raggedright\arraybackslash}p{(\columnwidth - 6\tabcolsep) * \real{0.3200}}
  >{\raggedright\arraybackslash}p{(\columnwidth - 6\tabcolsep) * \real{0.2100}}@{}}
\toprule\noalign{}
\begin{minipage}[b]{\linewidth}\raggedright
Larva, \fbx{≥}1 synapse
\end{minipage} & \begin{minipage}[b]{\linewidth}\raggedright
All pairs
\end{minipage} & \begin{minipage}[b]{\linewidth}\raggedright
Near (19\% of pairs, 81\% of connections)
\end{minipage} & \begin{minipage}[b]{\linewidth}\raggedright
Deep (6.0\%, 42\%)
\end{minipage} \\
\midrule\noalign{}
\endhead
\bottomrule\noalign{}
\endlastfoot
Distance alone & 0.904 {[}0.892, 0.913{]} & 0.692 & 0.715 \\
Overlap alone & 0.925 {[}0.917, 0.931{]} & 0.718 & 0.617 \\
Degree & 0.835 {[}0.818, 0.852{]} & 0.772 & 0.804 \\
Degree + distance spline & 0.936 {[}0.927, 0.942{]} & 0.797 & 0.827 \\
Degree + overlap & 0.953 {[}0.947, 0.958{]} & 0.829 & 0.831 \\
Degree + distance + overlap & 0.955 {[}0.949, 0.960{]} & 0.836 & 0.836 \\
Gain: overlap over degree & +0.118 {[}+0.103, +0.132{]} & +0.057 {[}+0.045, +0.070{]} & +0.027 {[}+0.015, +0.039{]} \\
Gain: overlap beyond distance & +0.019 {[}+0.016, +0.022{]} & +0.039 {[}+0.030, +0.048{]} & +0.009 {[}+0.001, +0.019{]} \\
Gain: real − aligned orientation & +0.021 {[}+0.017, +0.024{]} & +0.036 {[}+0.027, +0.045{]} & +0.010 {[}+0.003, +0.017{]} \\
Gain: real − sphere & +0.016 {[}+0.013, +0.019{]} & +0.033 {[}+0.026, +0.041{]} & +0.012 {[}+0.005, +0.018{]} \\
\end{longtable}

\begin{longtable}[]{@{}
  >{\raggedright\arraybackslash}p{(\columnwidth - 6\tabcolsep) * \real{0.3000}}
  >{\raggedright\arraybackslash}p{(\columnwidth - 6\tabcolsep) * \real{0.2000}}
  >{\raggedright\arraybackslash}p{(\columnwidth - 6\tabcolsep) * \real{0.3000}}
  >{\raggedright\arraybackslash}p{(\columnwidth - 6\tabcolsep) * \real{0.2000}}@{}}
\toprule\noalign{}
\begin{minipage}[b]{\linewidth}\raggedright
Hemibrain, \fbx{≥}1 synapse unless stated
\end{minipage} & \begin{minipage}[b]{\linewidth}\raggedright
All pairs
\end{minipage} & \begin{minipage}[b]{\linewidth}\raggedright
Near (21\% of pairs, 82\% of connections)
\end{minipage} & \begin{minipage}[b]{\linewidth}\raggedright
Deep (4.5\%, 38\%)
\end{minipage} \\
\midrule\noalign{}
\endhead
\bottomrule\noalign{}
\endlastfoot
Distance alone & 0.889 {[}0.887, 0.893{]} & 0.731 & 0.709 \\
Overlap alone & 0.932 {[}0.930, 0.934{]} & 0.798 & 0.706 \\
Degree & 0.822 {[}0.817, 0.825{]} & 0.734 & 0.680 \\
Degree + distance spline & 0.931 {[}0.929, 0.933{]} & 0.829 & 0.768 \\
Degree + overlap & 0.958 {[}0.957, 0.960{]} & 0.882 & 0.816 \\
Degree + distance + overlap & 0.961 {[}0.960, 0.962{]} & 0.887 & 0.830 \\
Gain: overlap over degree & +0.137 {[}+0.134, +0.141{]} & +0.148 {[}+0.144, +0.154{]} & +0.136 {[}+0.131, +0.145{]} \\
Gain: overlap beyond distance & +0.030 {[}+0.029, +0.031{]} & +0.058 {[}+0.056, +0.061{]} & +0.062 {[}+0.059, +0.069{]} \\
Gain: real − aligned orientation & +0.037 {[}+0.035, +0.038{]} & +0.065 {[}+0.063, +0.069{]} & +0.069 {[}+0.066, +0.074{]} \\
Gain: real − sphere & +0.027 {[}+0.026, +0.028{]} & +0.054 {[}+0.052, +0.056{]} & +0.057 {[}+0.055, +0.061{]} \\
\fbx{≥}5 synapses, gain beyond distance & +0.020 {[}+0.019, +0.021{]} & +0.034 {[}+0.032, +0.035{]} & +0.027 {[}+0.023, +0.029{]} \\
\fbx{≥}5 synapses, real − aligned orientation & +0.028 {[}+0.026, +0.029{]} & +0.039 {[}+0.036, +0.041{]} & +0.033 {[}+0.029, +0.035{]} \\
\end{longtable}

\subsection{Supplementary Table 3. Robustness of the gain beyond distance}

AUC gain from adding log overlap to degree + distance (held-out pairs, mean of five splits; 95\% intervals from 200 bootstrap resamples of neurons, or of whole cell types where stated). Near pairs: centre distance no greater than the combined spread of the two Gaussians (u \fbx{≤} 1). Exploratory.

\begin{longtable}[]{@{}
  >{\raggedright\arraybackslash}p{(\columnwidth - 4\tabcolsep) * \real{0.5354}}
  >{\raggedright\arraybackslash}p{(\columnwidth - 4\tabcolsep) * \real{0.2323}}
  >{\raggedright\arraybackslash}p{(\columnwidth - 4\tabcolsep) * \real{0.2323}}@{}}
\toprule\noalign{}
\begin{minipage}[b]{\linewidth}\raggedright
Analysis
\end{minipage} & \begin{minipage}[b]{\linewidth}\raggedright
All pairs
\end{minipage} & \begin{minipage}[b]{\linewidth}\raggedright
Near pairs
\end{minipage} \\
\midrule\noalign{}
\endhead
\bottomrule\noalign{}
\endlastfoot
Hemibrain, \fbx{≥}1 synapse: main analysis & +0.030 (0.029--0.031) & +0.058 (0.056--0.061) \\
unordered pairs, total degrees & +0.032 (0.030--0.035) & +0.062 (0.056--0.064) \\
cell-type block bootstrap & +0.030 (0.024--0.032) & +0.058 (0.046--0.065) \\
excluding the 10\% of neurons nearest the volume boundary & +0.032 (0.031--0.033) & +0.056 (0.054--0.059) \\
excluding the 20\% of neurons nearest the volume boundary & +0.033 (0.032--0.035) & +0.055 (0.052--0.057) \\
Hemibrain, \fbx{≥}5 synapses: main analysis & +0.020 (0.019--0.021) & +0.034 (0.032--0.035) \\
cell-type block bootstrap & +0.020 (0.016--0.022) & +0.034 (0.025--0.038) \\
Larva, \fbx{≥}1 synapse: main analysis & +0.019 (0.016--0.022) & +0.039 (0.030--0.048) \\
unordered pairs, total degrees & +0.019 (0.016--0.023) & +0.042 (0.031--0.052) \\
cell-type block bootstrap & +0.019 (0.010--0.030) & +0.039 (0.014--0.073) \\
\end{longtable}

Which part of the Gaussian carries the gain (hemibrain, \fbx{≥}1 synapse). The first two rows compare degree models with real orientations against aligned or random ones; the last four add, in turn, the distance scaled by the Gaussians' spread (log u), the overlap of spheres of equal volume (size), of aligned Gaussians (axis lengths) and of the real Gaussians (orientation) to degree + distance.

\begin{longtable}[]{@{}
  >{\raggedright\arraybackslash}p{(\columnwidth - 4\tabcolsep) * \real{0.4300}}
  >{\raggedright\arraybackslash}p{(\columnwidth - 4\tabcolsep) * \real{0.2900}}
  >{\raggedright\arraybackslash}p{(\columnwidth - 4\tabcolsep) * \real{0.2800}}@{}}
\toprule\noalign{}
\begin{minipage}[b]{\linewidth}\raggedright
Component
\end{minipage} & \begin{minipage}[b]{\linewidth}\raggedright
All pairs
\end{minipage} & \begin{minipage}[b]{\linewidth}\raggedright
Near pairs
\end{minipage} \\
\midrule\noalign{}
\endhead
\bottomrule\noalign{}
\endlastfoot
real minus aligned orientations & +0.037 (0.035--0.038) & +0.065 (0.063--0.069) \\
real minus random orientations & +0.043 (0.041--0.044) & +0.075 (0.073--0.078) \\
distance scaled by spread & −0.000 (−0.001--0.000) & +0.011 (0.010--0.011) \\
size & +0.004 (0.004--0.004) & +0.004 (0.004--0.005) \\
axis lengths & +0.001 (0.001--0.001) & +0.002 (0.002--0.003) \\
orientation & +0.026 (0.024--0.027) & +0.042 (0.039--0.043) \\
\end{longtable}

Exponent of overlap (coefficient of log O; 95\% intervals from 50 refits on cell-level bootstrap resamples): hemibrain, \fbx{≥}5 synapses, 1.17 (1.16--1.19) with both degrees and 1.09 (1.07--1.11) with the sender's alone; hemibrain, \fbx{≥}1 synapse, 1.10 (1.09--1.12) and 1.02 (1.01--1.03); larva, 0.78 (0.73--0.84) and 0.75 (0.70--0.80).

\subsection{Supplementary Table 4. Human temporal cortex (H01), exploratory}

Values as in Supplementary Table 2 for H01 (14,090 neurons; 2,218 senders with at least 20 outgoing synapses at axon-labelled sites). Before analysis, only 0.9\% of synapses had a sender with a soma, and 23\% of neuron outputs came from axon-labelled sites; merge errors near the sender can inflate overlap-based prediction. These values are shown for completeness and are not used for any conclusion.

\begin{longtable}[]{@{}
  >{\raggedright\arraybackslash}p{(\columnwidth - 6\tabcolsep) * \real{0.2574}}
  >{\raggedright\arraybackslash}p{(\columnwidth - 6\tabcolsep) * \real{0.2475}}
  >{\raggedright\arraybackslash}p{(\columnwidth - 6\tabcolsep) * \real{0.2475}}
  >{\raggedright\arraybackslash}p{(\columnwidth - 6\tabcolsep) * \real{0.2475}}@{}}
\toprule\noalign{}
\begin{minipage}[b]{\linewidth}\raggedright
Human temporal cortex (H01)
\end{minipage} & \begin{minipage}[b]{\linewidth}\raggedright
All pairs
\end{minipage} & \begin{minipage}[b]{\linewidth}\raggedright
Near
\end{minipage} & \begin{minipage}[b]{\linewidth}\raggedright
Deep
\end{minipage} \\
\midrule\noalign{}
\endhead
\bottomrule\noalign{}
\endlastfoot
Distance alone & 0.957 {[}0.953, 0.961{]} & 0.671 & 0.630 \\
Overlap alone & 0.976 {[}0.975, 0.979{]} & 0.746 & 0.667 \\
Gain beyond distance & +0.014 {[}+0.012, +0.018{]} & +0.035 {[}+0.030, +0.044{]} & +0.022 {[}+0.015, +0.040{]} \\
Real − aligned orientation & +0.002 {[}+0.002, +0.003{]} & +0.005 {[}+0.002, +0.008{]} & +0.002 {[}+0.000, +0.007{]} \\
Real − random orientation & +0.024 {[}+0.021, +0.027{]} & +0.051 {[}+0.043, +0.060{]} & +0.028 {[}+0.022, +0.047{]} \\
Real − sphere & +0.012 {[}+0.011, +0.014{]} & +0.047 {[}+0.040, +0.057{]} & +0.027 {[}+0.022, +0.046{]} \\
\end{longtable}

\subsection{Supplementary Table 5. Source papers of the larval neurons}

Counted from the source column of the published-neuron table (\texttt{neurons\_published\_2020\_12\_04.csv}, 1,051 neurons) distributed with the L1EM data. A neuron can list several papers, so the counts in the second column sum to more than 1,051. The analyses used the 1,019 of these neurons with complete skeletons and connectivity.

\begin{longtable}[]{@{}
  >{\raggedright\arraybackslash}p{(\columnwidth - 4\tabcolsep) * \real{0.4500}}
  >{\raggedright\arraybackslash}p{(\columnwidth - 4\tabcolsep) * \real{0.2500}}
  >{\raggedright\arraybackslash}p{(\columnwidth - 4\tabcolsep) * \real{0.3000}}@{}}
\toprule\noalign{}
\begin{minipage}[b]{\linewidth}\raggedright
Paper
\end{minipage} & \begin{minipage}[b]{\linewidth}\raggedright
Neurons listing the paper
\end{minipage} & \begin{minipage}[b]{\linewidth}\raggedright
Neurons listing only this paper
\end{minipage} \\
\midrule\noalign{}
\endhead
\bottomrule\noalign{}
\endlastfoot
Eichler et al.~2017, \url{https://doi.org/10.1038/nature23455} & 379 & 282 \\
Miroschnikow et al.~2018, \url{https://doi.org/10.7554/eLife.40247} & 221 & 99 \\
Eschbach et al.~2020, \url{https://doi.org/10.1038/s41593-020-0607-9} & 184 & 169 \\
Zarin et al.~2019, \url{https://doi.org/10.7554/eLife.51781} & 165 & 24 \\
Berck et al.~2016, \url{https://doi.org/10.7554/eLife.14859} & 160 & 102 \\
Larderet et al.~2017, \url{https://doi.org/10.7554/eLife.28387} & 72 & 70 \\
Kohsaka et al.~2019, \url{https://doi.org/10.1038/s41467-019-10695-y} & 68 & 0 \\
Heckscher et al.~2015, \url{https://doi.org/10.1016/j.neuron.2015.09.009} & 44 & 6 \\
Zwart et al.~2016, \url{https://doi.org/10.1016/j.neuron.2016.07.041} & 35 & 0 \\
Fushiki et al.~2016, \url{https://doi.org/10.7554/eLife.13253} & 32 & 2 \\
Dombrovski et al.~2019, \url{https://doi.org/10.1016/j.cub.2019.04.060} & 29 & 1 \\
Schlegel et al.~2016, \url{https://doi.org/10.7554/eLife.16799} & 28 & 13 \\
Burgos et al.~2018, \url{https://doi.org/10.7554/eLife.26016} & 17 & 0 \\
Carreira-Rosario et al.~2018, \url{https://doi.org/10.7554/eLife.38554} & 11 & 0 \\
Gerhard et al.~2017, \url{https://doi.org/10.7554/eLife.29089} & 10 & 2 \\
Ohyama et al.~2015, \url{https://doi.org/10.1038/nature14297} & 10 & 2 \\
Tastekin et al.~2018, \url{https://doi.org/10.7554/eLife.38740} & 8 & 8 \\
Takagi et al.~2017, \url{https://doi.org/10.1016/j.neuron.2017.10.030} & 4 & 0 \\
Jovanic et al.~2019, \url{https://doi.org/10.1016/j.cub.2019.01.009} (a) & 2 & 0 \\
No source listed & 1 & 1 \\
\end{longtable}

\begin{enumerate}
\def\labelenumi{(\alph{enumi})}
\tightlist
\item
  The table lists both ``Jovanic2018'' and ``Jovanic2019'' for the same two neurons; the former is the preprint of the same study (\url{https://doi.org/10.1101/244608}), so the two entries are merged and the published version is cited.
\end{enumerate}

``Dombrovski2019'' is Dombrovski et al., A plastic visual pathway regulates cooperative behavior in \emph{Drosophila} larvae, \emph{Curr. Biol.} 29, 1866--1876.e5 (2019).

\subsection{Supplementary Table 6. One Gaussian or a mixture of two or three per neuron}

AUC gain beyond distance (as in Supplementary Table 3; cell-level intervals) and AUC of overlap alone among near pairs, \fbx{≥}1 synapse. Mouse: axonal mixture of the sender and dendritic mixture of the receiver. A mixture of K Gaussians has 10K − 1 numbers (Methods). Intervals come from a separate bootstrap run and can differ in the last digit from those in Supplementary Tables 2 and 3. Exploratory.

\begin{longtable}[]{@{}
  >{\raggedright\arraybackslash}p{(\columnwidth - 10\tabcolsep) * \real{0.1700}}
  >{\raggedright\arraybackslash}p{(\columnwidth - 10\tabcolsep) * \real{0.0800}}
  >{\raggedright\arraybackslash}p{(\columnwidth - 10\tabcolsep) * \real{0.1600}}
  >{\raggedright\arraybackslash}p{(\columnwidth - 10\tabcolsep) * \real{0.1800}}
  >{\raggedright\arraybackslash}p{(\columnwidth - 10\tabcolsep) * \real{0.1800}}
  >{\raggedright\arraybackslash}p{(\columnwidth - 10\tabcolsep) * \real{0.2300}}@{}}
\toprule\noalign{}
\begin{minipage}[b]{\linewidth}\raggedright
Dataset
\end{minipage} & \begin{minipage}[b]{\linewidth}\raggedright
Gaussians
\end{minipage} & \begin{minipage}[b]{\linewidth}\raggedright
Numbers per neuron
\end{minipage} & \begin{minipage}[b]{\linewidth}\raggedright
Gain, all pairs
\end{minipage} & \begin{minipage}[b]{\linewidth}\raggedright
Gain, near pairs
\end{minipage} & \begin{minipage}[b]{\linewidth}\raggedright
Overlap alone, near pairs
\end{minipage} \\
\midrule\noalign{}
\endhead
\bottomrule\noalign{}
\endlastfoot
Larva & 1 & 9 & +0.019 (0.016--0.023) & +0.039 (0.030--0.049) & 0.718 \\
Larva & 2 & 19 & +0.027 (0.022--0.031) & +0.063 (0.048--0.073) & 0.786 \\
Larva & 3 & 29 & +0.034 (0.029--0.039) & +0.087 (0.070--0.099) & 0.825 \\
Hemibrain & 1 & 9 & +0.030 (0.029--0.031) & +0.058 (0.056--0.061) & 0.798 \\
Hemibrain & 2 & 19 & +0.045 (0.044--0.047) & +0.100 (0.097--0.103) & 0.875 \\
Hemibrain & 3 & 29 & +0.052 (0.050--0.053) & +0.117 (0.114--0.121) & 0.903 \\
Mouse visual cortex & 1 & 9 & +0.008 (0.007--0.010) & +0.004 (0.002--0.006) & 0.625 \\
Mouse visual cortex & 2 & 19 & +0.015 (0.013--0.018) & +0.013 (0.010--0.016) & 0.662 \\
Mouse visual cortex & 3 & 29 & +0.017 (0.014--0.020) & +0.015 (0.012--0.018) & 0.671 \\
\end{longtable}

\end{document}